\documentclass[aps,prl,reprint,amsmath,amssymb,longbibliography,nofootinbib,superscriptaddress]{revtex4-2}
\usepackage[T1]{fontenc}
\usepackage[utf8]{inputenc}
\usepackage{bm,graphicx,booktabs}
\usepackage{hyperref}
\hypersetup{colorlinks=true,linkcolor=blue,citecolor=blue,urlcolor=blue,
  bookmarksnumbered=true,bookmarksopen=true,bookmarksopenlevel=1,
  pdfauthor={Nicola Bortolotti, Jinglong Liu, Antonino Marcianò, Kristian Piscicchia},
  pdftitle={Underground Experiments for High-Frequency Gravitational Waves}}

\newcommand{\PT}{\mathsf P_{\!T}}
\newcommand{\dd}{\mathrm d}
\newcommand{\ii}{\mathrm i}
\newcommand{\hP}{h_{\rm P}}
\newcommand{\rhoc}{\rho_{c,E}}

\begin{document}
\title{Underground Experiments for High-Frequency Gravitational Waves}

\author{Nicola Bortolotti}
\email{nicola.bortolotti@uj.edu.pl}
\affiliation{Faculty of Physics, Astronomy and Applied Computer Science, Jagiellonian University, S. Łojasiewicza 11, 30-348, Kraków, Poland}
\affiliation{Laboratori Nazionali di Frascati INFN, Frascati (Rome), Italy, EU}

\author{Catalina Curceanu}
\email{catalina.curceanu@lnf.infn.it}
\affiliation{Laboratori Nazionali di Frascati INFN, Via Enrico Fermi 54, 00044, Frascati, Italy}
\affiliation{IFIN-HH, Institutul National pentru Fizica si Inginerie Nucleara Horia Hulubei, 30 Reactorului, 077125,
Magurele, Romania}

\author{Matthias Laubenstein}
\email{matthias.laubenstein@lngs.infn.it}
\affiliation{Laboratori Nazionali del Gran Sasso, INFN, Italy}

\author{Jinglong Liu}
\email{jinglong\_liu@sjtu.edu.cn}
\affiliation{State Key Laboratory of Dark Matter Physics, Tsung-Dao Lee Institute \& School of Physics and Astronomy, Shanghai Jiao Tong University, Shanghai 201210, China}

\author{Antonino Marcian\`o}
\email{marciano@fudan.edu.cn}
\affiliation{Center for Field Theory and Particle Physics \& Department of Physics, Fudan University, 200433 Shanghai, China}
\affiliation{Laboratori Nazionali di Frascati INFN, Frascati (Rome), Italy, EU}

\author{Kristian Piscicchia}
\email{kristian.piscicchia@cref.it}
\affiliation{Laboratori Nazionali di Frascati INFN, Frascati (Rome), Italy, EU}
\affiliation{IFIN-HH, Institutul National pentru Fizica si Inginerie Nucleara Horia Hulubei, 30 Reactorului, 077125, Magurele, Romania}

\begin{abstract}
\noindent 
Gravitational waves (GWs) traversing a static electric field convert into photons of the same frequency with an amplitude governed directly by the spatial Fourier transform of the charge distribution, removing the need for external magnets. We establish a unified formalism for this charge-driven conversion, deriving both the elastic cross section for screened spherical atoms and the sky-averaged angular power spectrum of a fixed electric dipole. Applying a uniform profile-likelihood and background-free counting analysis to three underground rare-event experiments—XENONnT SR0, PandaX-4T, and an LNGS HPGe spectrometer—we obtain continuous, full-sky ($4\pi$) coverage across more than three decades in frequency ($3.6\times10^{17}\text{--}9.2\times10^{20}$~Hz, $1\text{--}3800$~keV), setting 90\%~C.L. characteristic-strain limits down to $2.86\times10^{-27}$, $6.27\times10^{-28}$, and $1.11\times10^{-26}$, respectively. Beyond the keV--MeV atomic regime, we show that coherent, rotatable arrays of aligned dipoles and periodically structured targets open a broadband, directional path into largely uncharted MHz--THz spectral gaps where conventional interferometers and resonant cavities lose sensitivity.
\end{abstract}
\maketitle

\textit{Introduction.} --- A gravitational wave (GW) traversing a static electromagnetic field excites an effective current oscillating at the wave frequency, converting gravitational radiation into photons with no frequency shift~\cite{boughn1975electromagnetic,DeLogi:1977}. While experimental implementations of this mechanism have overwhelmingly relied on macroscopic magnetic fields—ranging from microwave cavities~\cite{Berlin2022Microwave,ReinaValero2025RADES,Kim2026CAPP} and pumped superconducting resonators~\cite{Berlin2023MechanicalBars,Fischer2025MAGO,Dokuyucu2026MAGO} to solar helioscopes~\cite{Ejlli2019ConversionLimits}—conversion in a static \emph{electric} field obeys a qualitatively different architecture. Because the radiated amplitude directly samples the spatial Fourier transform of the static charge distribution $\rho(\mathbf x)$, the geometry of the charges themselves determines both the accessible frequency scale and the angular pattern of the emitted photons, eliminating the need for external high-field magnets and removing their volume, bandwidth, and pointing constraints.

This charge-driven conversion offers a versatile route into the largely unexplored GW spectrum above the kHz band~\cite{Aggarwal2021UHF,Aggarwal2025Above10kHz}, where conventional interferometers and mechanical bars lose sensitivity as wavelengths shrink, yet early-Universe dynamics and exotic compact objects—including sub-solar primordial black hole mergers~\cite{Aggarwal2021UHF,Aggarwal2025Above10kHz}, Hawking evaporation~\cite{Anantua2009PBH,Ireland2023PBH}, and primordial thermal or reheating plasmas~\cite{nakayama2019stochastic,Ringwald2021Thermometer}—can leave clean signatures free of standard astrophysical foregrounds. 

Crucially, static electric fields unlock two distinct detection regimes. At keV--MeV photon energies, the screened charge distributions of atoms inside ultra-low-background underground detectors act simultaneously as converter and calorimeter: photons produced locally are absorbed in situ, turning existing noble-liquid and solid-state rare-event experiments into broadband, full-sky ($4\pi$) probes of hard X-ray and $\gamma$-ray GWs. Conversely, at lower frequencies (MHz to THz), engineered ensembles of aligned electric dipoles break isotropy even under a stochastic background, imprinting a quadrupolar emission pattern that can be modulated by reorienting the dipole axis.

In this Letter, we establish the unified formalism for static electric-field GW conversion and apply it across both regimes. We derive the elastic differential cross section for screened spherical atoms alongside the sky-averaged angular power spectrum of a fixed electric dipole. We then perform a uniform statistical analysis—combining profile-likelihood fits with background-independent Poisson counting benchmarks—of three complementary underground data sets: XENONnT Science Run~0~\cite{XENONnT2022SR0}, PandaX-4T~\cite{PandaX2026nuDM}, and an underground high-purity germanium (HPGe) spectrometer at LNGS including its surrounding copper and lead shielding~\cite{donadi2021underground,donadi2021novel}. Together, these targets yield continuous strain bounds over more than three decades in frequency ($3.63\times10^{17}\text{--}9.16\times10^{20}$~Hz, $1\text{--}3800$~keV). Finally, we assess current modeling uncertainties and characterize how coherent, rotatable dipole arrays can extend electric-field GW detection across the MHz--THz regime, opening a unified path toward uncharted high-frequency spectral gaps beyond conventional interferometers and resonant cavities.

\textit{GW induced radiation power.} --- Let $\hat{\mathbf k}$ and $\mathbf n$ be the incident GW and outgoing photon directions, $\mu=\hat{\mathbf k}\cdot\mathbf n$, and $\mathbf Q=(\omega/c)(\mathbf n-\hat{\mathbf k})$, where $\omega=2\pi f$. We neglect recoil and inelastic transitions, so that $E=\hP f$ with $\hP$ Planck's constant. Linearizing Maxwell's equations about a static electric field gives a conserved source oscillating at $\omega$. Its radiation amplitude samples the spatial Fourier transform $\widetilde\rho(\mathbf Q)$ of the charge density. For unpolarized incident radiation the differential cross section in SI units is
\begin{equation}
 \frac{\dd\sigma}{\dd\Omega_n}
 =\frac{G|\widetilde\rho(\mathbf Q)|^2}{8\pi\epsilon_0c^4}
 \frac{(1+\mu)(1+\mu^2)}{1-\mu}.
 \label{eq:cross}
\end{equation}
For a neutral spherical atom of nuclear charge $Ze$, $\widetilde\rho=e[Z-F_e(Q)]$, where $F_e$ is the electron form factor. Screening makes the forward integral finite since $Z-F_e(Q)$ vanishes as $Q^2$. We integrate Eq.~\eqref{eq:cross} using the tabulated Rayleigh form factors of xenon, germanium, copper, and lead~\cite{Schoonjans2011xraylib}.

For a stationary, isotropic, unpolarized background, let $S_h$ be the one-sided strain spectrum summed over polarizations and integrated over the sky~\cite{RomanoCornish2017}. We use
\begin{equation}
 h_c^2(f)=fS_h(f),\qquad
 \frac{\dd\rho_{\rm GW}}{\dd\ln f}
 =\frac{\pi c^2}{4G}f^2 h_c^2(f).
 \label{eq:psd}
\end{equation}
The power radiated by one center per unit frequency and outgoing solid angle follows from an average over incident directions,
\begin{equation}
 \frac{\dd^2\langle P_\gamma\rangle}{\dd f\,\dd\Omega_n}
 =\frac{\pi c^3 f^2 S_h(f)}{4G}
 \int\frac{\dd\Omega_k}{4\pi}\,
       \frac{\dd\sigma}{\dd\Omega_n}.
 \label{eq:power}
\end{equation}
For a spherical atom the emission is isotropic. With $\sigma(E)=\int\dd\Omega_n\,\dd\sigma/\dd\Omega_n$ the total spectrum is
\begin{equation}
 \frac{\dd\langle P_\gamma\rangle}{\dd f}
 =\frac{\pi c^3 f^2}{4G}\,S_h(f)\,\sigma(\hP f).
 \label{eq:total-power}
\end{equation}

A fixed electric dipole $\mathbf p$ retains a preferred direction even after the sky average. Substituting $\widetilde\rho=-{\rm i}\mathbf p\cdot\mathbf Q$ in Eq.~\eqref{eq:cross} gives
\begin{equation}
 \frac{\dd^2\langle P_\gamma\rangle_{\rm dip}}{\dd f\,\dd\Omega_n}
 =\frac{\omega^4 S_h(f)}{960\pi^2\epsilon_0 c^3}
 \left[7p^2-(\mathbf p\cdot\mathbf n)^2\right].
 \label{eq:dipole}
\end{equation}
Thus two narrow channels of equal acceptance oriented along orthogonal axes $\hat{\mathbf x}$ and $\hat{\mathbf y}$ receive powers $P_x$ and $P_y$ in the ratio $7{:}6$ when the dipole axis lies along $\hat{\mathbf y}$, giving a normalized difference $(P_x-P_y)/(P_x+P_y)=1/13$. Random orientations erase this quadrupole. We use the screened spherical-atom response for all three data sets and reserve Eq.~\eqref{eq:dipole} for a target with controlled alignment.

\textit{From power to events.} --- Dividing the power spectrum by $E$ and using $\dd f=\dd E/\hP$ gives the photon yield. For $N_r$ independent atoms observed for a live time $T_r$ in run $r$, the predicted signal in reconstructed bin $i$ is
\begin{equation}
 s_{ri}=\frac{\pi c^3 N_rT_r}{4G\hP^2}
 \int_B\!\dd E\,h_c^2(E/\hP)\,\sigma(E)\,
       \varepsilon_r(E)P_{ri}(E).
 \label{eq:counts}
\end{equation}
Here $\varepsilon_r$ is the probability of detection and selection before the energy cut, and $P_{ri}$ is the conditional probability of reconstruction in bin $i$. We test one true-energy band $B$ at a time, with $h_c=h_j$ over a width $\Delta E=\hP\Delta f$ about $E_j$ and zero elsewhere. Each limit is pointwise. Neighboring tests share reconstructed bins.

To obtain a background-independent benchmark for every target, we also compute a conservative counting bound that attributes all $N$ events observed in the signal window to a putative GW signal. If this window accepts $S_*$ signal photons at reference strain $h_*$, the exact one-sided 90\% Poisson upper limit is
\begin{equation}
 h_{c,90}^{\rm count}
 = h_*\sqrt{\frac{U_{90}(N)}{S_*}},\qquad
 U_{90}(N)=\tfrac12\chi^2_{2(N+1),\,0.90}.
 \label{eq:count}
\end{equation}
Here $U_{90}(N)$ is the upper endpoint for the total mean, bounding the signal conservatively for any nonnegative background within the assumed detector response.

\begin{table*}[t]
\centering
\caption{Summary of the three underground data sets and resulting 90\%~C.L. upper limits on characteristic strain $h_c$ and band-integrated strain $h_B$. Frequency ranges denote band centers, whereas energy ranges give the outer band edges. For HPGe, the exposure refers to the active Ge crystal (1.98~kg over 61.8~d); passive Cu (408.1~kg) and Pb (1.15~kg) shielding components are included via Monte Carlo detection efficiencies~\cite{donadi2021underground,donadi2021novel}.}
\label{tab:summary}
\setlength{\tabcolsep}{1.3pt}
\footnotesize
\begin{ruledtabular}
\begin{tabular}{lcccccc}
Experiment & Target & Exposure & Energy (Frequency) & $\Delta E$ & Best $h_{c,90}$ (at $E$) & Best $h_{B,90}$ \\
\hline
XENONnT SR0~\cite{XENONnT2022SR0} & Liquid Xe & $1.16\text{ t\,yr}$ & $1\text{--}30\text{ keV}$ ($3.63\times10^{17}\text{--}7.13\times10^{18}\text{ Hz}$) & $1\text{ keV}$ & $2.86\times10^{-27}$ ($22.5\text{ keV}$) & $6.04\times10^{-28}$ \\
PandaX-4T~\cite{PandaX2026nuDM} & Liquid Xe & $0.440\text{ t\,yr}$ & $20\text{--}2800\text{ keV}$ ($5.32\times10^{18}\text{--}6.77\times10^{20}\text{ Hz}$) & $4\text{ keV}$ & $6.27\times10^{-28}$ ($2486\text{ keV}$) & $2.51\times10^{-29}$ \\
HPGe LNGS~\cite{donadi2021underground,donadi2021novel} & Ge (+Cu, Pb) & $122.5\text{ kg\,d}$ & $1.0\text{--}3.8\text{ MeV}$ ($2.44\times10^{20}\text{--}9.16\times10^{20}\text{ Hz}$) & $20\text{ keV}$ & $1.11\times10^{-26}$ ($1670\text{ keV}$) & $1.10\times10^{-27}$ \\
\end{tabular}
\end{ruledtabular}
\end{table*}

\textit{Liquid-xenon limits.} --- We apply the same profile-likelihood and counting framework to the public electronic-recoil spectra of XENONnT Science Run~0 (SR0)~\cite{XENONnT2022SR0} and PandaX-4T (Run~0 and Run~1)~\cite{PandaX2026nuDM}, assuming full single-site photon energy deposition and Gaussian energy smearing. In each true-energy band, we maximize a Poisson likelihood with nonnegative background normalizations profiled at fixed $h_j^2\geq0$, setting the one-sided 90\% limit at $-2\ln(\mathcal L/\mathcal L_{\rm max})=1.642$~\cite{Cowan2011Asymptotic} and evaluating the expected sensitivity on an Asimov background data set.

For XENONnT SR0 ($1.16$~tonne~yr), we scan 29 contiguous 1~keV bands across 1--30~keV ($3.63\times10^{17}$--$7.13\times10^{18}$~Hz) using the published energy-dependent detection efficiency, resolution, and background template with a single global normalization~\cite{XENONnT2022SR0}. The observed profile limit improves from $4.65\times10^{-26}$ at 1.5~keV to
\begin{equation}
 h_{c,90}^{\rm prof}=2.86\times10^{-27}
 \quad\text{at}\quad 5.440\times10^{18}~\mathrm{Hz}\;\text{(22.5~keV)},
 \label{eq:xnt}
\end{equation}
closely tracking the Asimov expectation ($4.48\times10^{-27}$ at 22.5~keV, minimum $4.14\times10^{-27}$ at 27.5~keV) while conservative counting without background subtraction reaches $1.22\times10^{-26}$ at 28.5~keV.

\begin{figure*}[t]
 \centering
 \includegraphics[width=\textwidth]{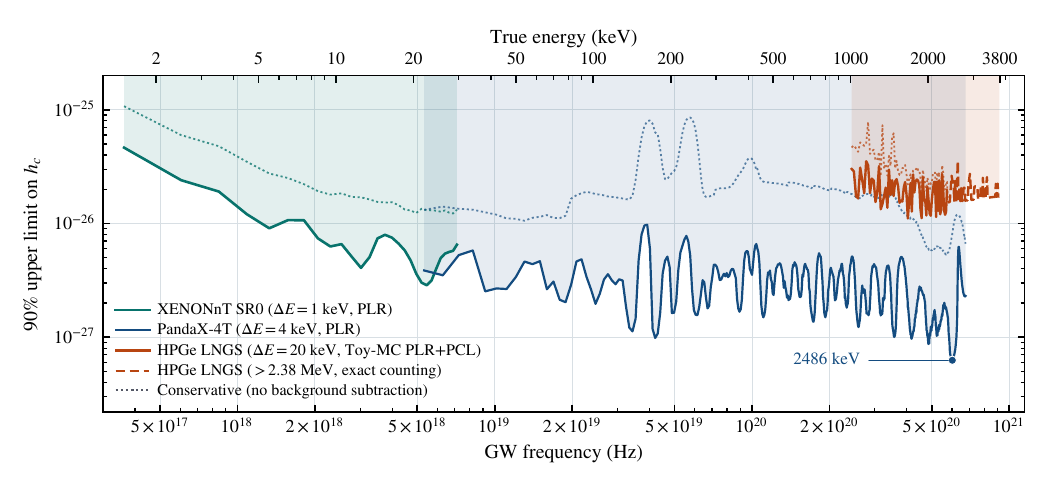}
 \caption{Combined pointwise 90\% upper limits on characteristic strain $h_c$ across more than three decades in frequency ($3.63\times10^{17}$--$9.16\times10^{20}$~Hz, 1--3800~keV). Solid curves show profile-likelihood limits from XENONnT SR0 ($\Delta E=1$~keV, teal)~\cite{XENONnT2022SR0}, PandaX-4T ($\Delta E=4$~keV, blue)~\cite{PandaX2026nuDM}, and the LNGS HPGe detector below 2.38~MeV ($\Delta E=20$~keV, toy-MC-calibrated PLR with PCL, red)~\cite{donadi2021underground,donadi2021novel}. The dashed red curve above 2.38~MeV shows the exact Poisson counting limit from HPGe [Eq.~\eqref{eq:count}]. Dotted curves of matching colors denote conservative counting bounds without background subtraction for all three targets; shaded regions above the primary limits indicate excluded parameter space. The dot marks the PandaX-4T minimum at 2486~keV.}
 \label{fig:unified}
\end{figure*}

For PandaX-4T ($0.440$~tonne~yr across Run~0 and Run~1), we scan 695 contiguous 4~keV bands spanning 20--2800~keV ($5.32\times10^{18}$--$6.77\times10^{20}$~Hz) using the run-specific quality efficiencies and energy calibrations of Ref.~\cite{PandaX2025ALP}. Because the spectrum spans two decades in energy, we perform a joint two-run fit in a local sliding window of half-width $4\sigma_j$ around each center $E_j$, profiling an independent background normalization per run. The strongest observed limit is
\begin{equation}
 h_{c,90}^{\rm prof}=6.27\times10^{-28}
 \quad\text{at}\quad 6.011\times10^{20}~\mathrm{Hz}\;\text{(2486~keV)},
 \label{eq:xe}
\end{equation}
where a downward fluctuation relative to the sidebands tightens the bound below the Asimov expectation of $1.47\times10^{-27}$ (e.g., at 290~keV the limit is $3.36\times10^{-27}$). Over the 20--30~keV overlap, XENONnT SR0 and PandaX-4T yield consistent strain sensitivities (Fig.~\ref{fig:unified}).

\textit{HPGe LNGS limits.} --- To test GW-to-photon conversion in an independent solid-state target and extend coverage above the 2.8~MeV xenon endpoint, we analyze the low-background spectrum collected underground at LNGS with a shielded HPGe detector~\cite{donadi2021underground,donadi2021novel} over a live time of $5.34\times10^6$~s ($61.8$~d). The signal model sums the conversion yields from the active Ge crystal ($1.98$~kg, $122.5$~kg~d exposure) and the surrounding Cu ($408.1$~kg across inner, block, and shield components) and Pb ($1.15$~kg) setup components. Each volume is weighted by an energy-dependent full-energy-peak detection efficiency obtained from a dedicated Monte Carlo simulation of the apparatus~\cite{donadi2021underground,donadi2021novel}, which already accounts for detector geometry, self-absorption, and photon transport across the crystal and shielding.

We partition the 1.0--3.8~MeV spectrum (672 events) into 140 contiguous 20~keV bands ($2.44\times10^{20}$--$9.16\times10^{20}$~Hz) and adopt two statistical regimes separated at 2.38~MeV. Below 2.38~MeV (69 bands), we perform local profile-likelihood fits against the simulated background template; to account for low bin counts, the 90\% threshold $q_{90}$ is calibrated via toy Monte Carlo pseudoexperiments and bounded from below by the $-1\sigma$ expected sensitivity via the power-constrained limit (PCL) prescription~\cite{Cowan2011PCL}. The strongest HPGe bound is
\begin{equation}
 h_{c,90}^{\rm HPGe}=1.11\times10^{-26}
 \quad\text{at}\quad 4.038\times10^{20}~\mathrm{Hz}\;\text{(1670~keV)},
 \label{eq:hpge}
\end{equation}
compared with a median expected sensitivity of $1.53\times10^{-26}$ and a conservative counting bound of $2.20\times10^{-26}$. Above 2.38~MeV (71 bands, mostly zero-count), background modeling becomes statistics-limited and we report exact one-sided Poisson counting bounds [Eq.~\eqref{eq:count}] without background subtraction (dashed red curve in Fig.~\ref{fig:unified}). Above the 2.8~MeV PandaX-4T endpoint, this yields background-free-dominated limits of $(1.59\text{--}2.74)\times10^{-26}$, reaching $1.73\times10^{-26}$ at $9.164\times10^{20}$~Hz (3.79~MeV).

\textit{Comparison across targets and bandwidths.} --- Figure~\ref{fig:unified} compiles the 90\% upper limits on $h_c$ from XENONnT SR0, PandaX-4T, and LNGS HPGe, providing continuous coverage across more than three decades in frequency ($3.63\times10^{17}$--$9.16\times10^{20}$~Hz). Above 30 keV up to 2.8 MeV, PandaX-4T sets the tightest bounds owing to its large xenon exposure and broad energy reach; XENONnT SR0 anchors the 1--30~keV X-ray region, and HPGe independently constrains the 1.0--2.8~MeV range in germanium before extending the search uniquely from 2.8 to 3.8~MeV.

The vertical separation between the curves reflects not only exposure, atomic number ($Z_{\rm Xe}=54$ vs $Z_{\rm Ge}=32$), detection efficiency, and backgrounds, but also the assumed signal bandwidth ($\Delta E=1$, 4, and 20~keV). For a smooth response, Eq.~\eqref{eq:counts} gives $s_{ri}\propto h_j^2\Delta E$ to leading order, so $h_{c,90}\propto(\Delta E)^{-1/2}$. We remove this leading bandwidth dependence by expressing each limit in terms of the band-integrated strain,
\begin{equation}
 h_B^2=\int_{\hP f\in B} h_c^2(f)\,\dd\ln f
 =h_j^2\ln\frac{E_j+\Delta E/2}{E_j-\Delta E/2}.
 \label{eq:band}
\end{equation}
For the benchmark limits in Eqs.~\eqref{eq:xnt}, \eqref{eq:xe}, and \eqref{eq:hpge}, Eq.~\eqref{eq:band} gives $h_{B,90}=6.04\times10^{-28}$ (XENONnT SR0 at 22.5~keV), $3.945\times10^{-28}$ (PandaX-4T at 290~keV, improving to $2.51\times10^{-29}$ at 2486~keV), and $1.21\times10^{-27}$ (HPGe at 1670~keV, reaching $1.10\times10^{-27}$ at 2150~keV and $1.26\times10^{-27}$ at 3790~keV). Full $h_B$ curves and spectral-shape-independent counting bounds are presented in the \hyperlink{supplement.0}{Supplemental Material}.

\textit{Discussion and outlook.} --- Combining dual-phase liquid-xenon detectors with an underground HPGe spectrometer establishes a multi-target probe of high-frequency GWs from soft X-rays to multi-MeV $\gamma$ rays. This frequency band remains largely unexplored by direct laboratory searches: existing magnetic-conversion bounds from the CAST helioscope~\cite{Ejlli2019ConversionLimits} cover only a narrow X-ray window around $(5\text{--}12)\times10^{18}$~Hz ($\sim21\text{--}50$~keV) and carry strong directional dependence, weakening to $h_c\sim8\times10^{-26}$ for an isotropic stochastic background~\cite{Liu2024Planetary,Aggarwal2025Above10kHz}. By contrast, underground atomic-conversion searches provide continuous, intrinsically isotropic ($4\pi$) coverage across more than three decades in frequency ($3.63\times10^{17}$--$9.16\times10^{20}$~Hz), while comparing profile-likelihood and background-free counting limits across all three targets makes the role of background modeling transparent.

Several modeling limitations remain in our current bounds. A quantitative improvement in liquid xenon requires a full migration matrix for internally produced photons, including multisite Compton scattering and escape at MeV energies; even under full single-site deposition, alternative PandaX-4T calibrations shift the median profile limit by 6.9\%~\cite{PandaX2026DoubleBeta}. In XENONnT SR0, our limits rely on the published efficiency, resolution, and background templates over 1--30~keV~\cite{XENONnT2022SR0}. Across all targets, treating atoms as independent elastic scatterers neglects inelastic channels and multi-atom correlations, rendering the atomic cross section conservative. Finally, the $f^2$ factor in Eq.~\eqref{eq:psd} implies that even the strongest laboratory bounds still allow a band-integrated GW energy density well above the cosmological radiation bound~\cite{Aggarwal2025Above10kHz}.

\begin{figure*}[t]
 \centering
 \includegraphics[width=\textwidth]{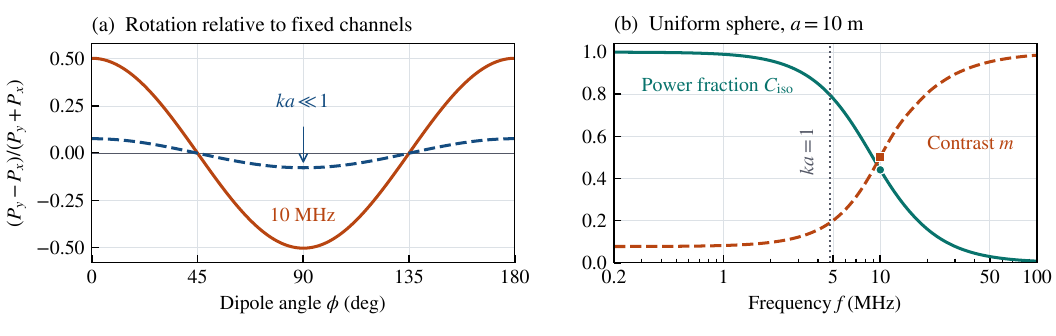}
 \caption{Idealized benchmark radiation response of a uniform spherical distribution (radius $a=10$~m) of aligned point electric dipoles in an isotropic, unpolarized GW background. (a) Normalized power difference $(P_x-P_y)/(P_x+P_y)$ between two narrow orthogonal channels along $\hat{\mathbf x}$ and $\hat{\mathbf y}$ as the dipole axis rotates in the $xy$ plane, shown in the compact limit $ka\ll1$ (dashed, peak modulation amplitude $m=1/13$) and at $10$~MHz (solid, $m=0.503$). (b) Total radiated power fraction $C_{\rm iso}$ relative to a point-like dipole of the same total moment (solid) and peak modulation amplitude $m$ from panel (a) (dashed) versus frequency. The vertical line marks the coherence scale $ka=1$ ($4.77$~MHz), and symbols indicate the $10$~MHz operating point. Because both $C_{\rm iso}$ and the normalized angular modulation depend solely on the dimensionless product $ka=\omega a/c$, these curves remain invariant under rescaling $a$ at fixed $ka$ (e.g., shifting $ka=1$ to $4.77$~GHz for $a=1$~cm).}
 \label{fig:dipole}
\end{figure*}

Looking beyond unpolarized atomic targets at keV--MeV energies, macroscopic dipole alignment offers a route to extend electric-field conversion toward much lower frequencies while introducing directional sensitivity. As shown in Eq.~\eqref{eq:dipole}, rotating an aligned target by $90^\circ$ relative to two fixed channels interchanges the transverse and axial rates, whereas reversing all dipoles leaves the intensity invariant. For an array of $N$ aligned cells at positions $\mathbf x_m$, the single-cell differential cross section is multiplied by $|\sum_{m=1}^N\exp(-{\rm i}\mathbf Q\cdot\mathbf x_m)|^2$, producing coherent enhancement whenever $|\mathbf Q\cdot(\mathbf x_m-\mathbf x_l)|\ll1$. As an idealized benchmark, Fig.~\ref{fig:dipole} evaluates a continuous distribution of point dipoles in a uniform sphere of radius $a=10$~m, for which the coherence scale $ka=\omega a/c=1$ lies at $4.77$~MHz. Well below this scale ($ka\ll1$), the total coherent cross section scales as $f^2$ and the two-channel modulation amplitude matches the single-dipole limit $m=1/13$. Above $ka\sim1$, as the forward emission lobe narrows, the total coherent cross section approaches a constant (within the continuum and point-dipole approximations) while the fractional modulation $m$ increases—reaching $50.3\%$ at 10~MHz while retaining $44.1\%$ of the compact-source power—because the longitudinal weight vanishes on axis while the transverse weight remains finite. Crucially, the normalized angular modulation and coherence fraction $C_{\rm iso}$ depend solely on $ka$ and therefore remain invariant when rescaling the array radius at fixed $ka$ (while the absolute radiated power scales with $a$ and the total dipole moment). Rescaling uniform dipole arrays from meter to centimeter dimensions thus provides a broadband, rotationally modulated complement to narrowband magnetized cavities, pumped superconducting resonators, and mechanical bars across the MHz--GHz range~\cite{Berlin2022Microwave,ReinaValero2025RADES,Kim2026CAPP,Berlin2023MechanicalBars,Fischer2025MAGO,Dokuyucu2026MAGO}. More importantly, exploiting the array structure factor $|\sum_{m=1}^N\exp(-{\rm i}\mathbf Q\cdot\mathbf x_m)|^2$ in periodically poled or layered dipole architectures (with sub-millimeter to micrometer spacing $d\sim\lambda$) can sustain coherence across macroscopic target volumes in the largely uncharted sub-THz to THz window ($\sim30~\mathrm{GHz}\text{--}10~\mathrm{THz}$, $E\sim10^{-4}\text{--}4\times10^{-2}$~eV), bridging a regime where conventional resonant cavities lose volume and direct laboratory GW bounds remain scarce. Combined with future eV-to-sub-keV low-threshold underground detectors extending the in-situ atomic channel below 1~keV, static electric-field conversion thus establishes a unified framework capable of spanning the entire high-frequency spectrum from the MHz band up to MeV photon energies ($\sim 10^{21}$~Hz), directly targeting spectral gaps where conventional interferometers and resonant cavities lose sensitivity. A dedicated analysis of these low-frequency architectures and their experimental realization is deferred to a future paper.

The \hyperlink{supplement.0}{Supplemental Material} gives the derivations, response and likelihood checks, band-integrated $h_B$ limits, and finite-array calculations (see also Refs.~\cite{Abe2021Atomic,KortrightThompson,Ratzinger:2024,maggiore2008gravitational,donadi2021novel,piscicchia2024x,PandaX2025ER,Dandoy2024NeutronStars,Gue2026Overlap,Berlin2022Microwave,ReinaValero2025RADES,Kim2026CAPP,Berlin2023MechanicalBars,Fischer2025MAGO,Dokuyucu2026MAGO,Anholm:2008wy,Ejlli2019ConversionLimits,Liu2024Planetary,Lella2024Galactic,Caprini:2015zlo,Aggarwal2021UHF,Ringwald2021Thermometer} therein).

\textit{Data availability.} --- The PandaX-4T and XENONnT SR0 spectra and nominal backgrounds are publicly available~\cite{PandaX2026nuDM,XENONnT2022SR0}. The LNGS HPGe spectrum~\cite{donadi2021underground,donadi2021novel} and the corresponding Monte Carlo simulation results supporting this study are available from the authors upon reasonable request; while the underlying Geant4 simulation framework is freely accessible~\cite{donadi2021underground,donadi2021novel}, specific experimental geometry details implemented in the simulation code are protected by a non-disclosure agreement with the manufacturer. The analysis code and derived strain-limit tables are available from the authors upon reasonable request.

\bibliography{references}

@article{Anholm:2008wy,
    author = "Anholm, Melissa and Ballmer, Stefan and Creighton, Jolien D. E. and Price, Larry R. and Siemens, Xavier",
    title = "{Optimal strategies for gravitational wave stochastic background searches in pulsar timing data}",
    eprint = "0809.0701",
    archivePrefix = "arXiv",
    primaryClass = "gr-qc",
    doi = "10.1103/PhysRevD.79.084030",
    journal = "Phys. Rev. D",
    volume = "79",
    pages = "084030",
    year = "2009"
}

@article{Anantua2009PBH,
  title = {Grand Unification Scale Primordial Black Holes: Consequences and Constraints},
  author = {Anantua, Richard and Easther, Richard and Giblin, John T.},
  journal = {Phys. Rev. Lett.},
  volume = {103},
  issue = {11},
  pages = {111303},
  numpages = {4},
  year = {2009},
  month = {Sep},
  publisher = {American Physical Society},
  doi = {10.1103/PhysRevLett.103.111303},
  eprint = {0812.0825},
  archivePrefix = "arXiv",
  primaryClass = "astro-ph"
}

@article{Ireland2023PBH,
  title = {Primordial gravitational waves from black hole evaporation in standard and nonstandard cosmologies},
  author = {Ireland, Aurora and Profumo, Stefano and Scharnhorst, Jordan},
  journal = {Phys. Rev. D},
  volume = {107},
  issue = {10},
  pages = {104021},
  numpages = {14},
  year = {2023},
  month = {May},
  publisher = {American Physical Society},
  doi = {10.1103/PhysRevD.107.104021},
  eprint = {2302.10188},
  archivePrefix = "arXiv",
  primaryClass = "gr-qc"
}

@article{boughn1975electromagnetic,
  title={Electromagnetic radiation induced by a gravitational wave},
  author={Boughn, Stephen},
  journal={Phys. Rev. D},
  doi={10.1103/PhysRevD.11.248},
  volume={11},
  number={2},
  pages={248},
  year={1975},
  publisher={APS}
}

@article{donadi2021novel,
  title={Novel {C}{S}{L} bounds from the noise-induced radiation emission from atoms},
  author={Donadi, Sandro and Piscicchia, Kristian and Del Grande, Raffaele and Curceanu, Catalina and Laubenstein, Matthias and Bassi, Angelo},
  journal={Eur. Phys. J. C},
  volume={81},
  number={8},
  pages={773},
  doi={10.1140/epjc/s10052-021-09556-0},
  year={2021},
  publisher={Springer}
}

@article{Cowan2011PCL,
  title={Power-constrained limits},
  author={Cowan, Glen and Cranmer, Kyle and Gross, Eilam and Vitells, Ofer},
  journal={arXiv preprint arXiv:1105.3166},
  year={2011}
}

@article{piscicchia2024x,
  title={X-ray emission from atomic systems can distinguish between prevailing dynamical wave-function collapse models},
  author={Piscicchia, Kristian and Donadi, Sandro and Manti, Simone and Bassi, Angelo and Derakhshani, Maaneli and Di{\'o}si, Lajos and Curceanu, Catalina},
  journal={Phys. Rev. Lett.},
  doi={10.1103/PhysRevLett.132.250203},
  volume={132},
  number={25},
  pages={250203},
  year={2024},
  publisher={APS}
}

@book{maggiore2008gravitational,
  title={Gravitational waves: Volume 1: Theory and experiments},
  author={Maggiore, Michele},
  volume={1},
  year={2008},
  publisher={Oxford University Press}
}

@article{Caprini:2015zlo,

    author = "Caprini, Chiara and others",

    title = "{Science with the space-based interferometer eLISA.

             II: Gravitational waves from cosmological phase transitions}",

    journal = "JCAP",

    volume = {2016},
    number = {04},

    year = "2016",

    pages = "001",

    doi = "10.1088/1475-7516/2016/04/001",

    eprint = "1512.06239",

    archivePrefix = "arXiv",

    primaryClass = "astro-ph.CO"

}

@article{DeLogi:1977,
    author = "De Logi, W. K. and Mickelson, A. R.",
    title = "{Electrogravitational Conversion Cross-Sections in Static Electromagnetic Fields}",
    doi = "10.1103/PhysRevD.16.2915",
    journal = "Phys. Rev. D",
    volume = "16",
    pages = "2915--2927",
    year = "1977"
}

@article{Ratzinger:2024,
    author = "Ratzinger, Wolfram and Schenk, Sebastian and Schwaller, Pedro",
    title = "{A coordinate-independent formalism for detecting high-frequency gravitational waves}",
    eprint = "2404.08572",
    archivePrefix = "arXiv",
    primaryClass = "gr-qc",
    reportNumber = "MITP-24-040",
    doi = "10.1007/JHEP08(2024)195",
    journal = "JHEP",
    volume = {2024},
    number = {08},
    pages = "195",
    year = "2024"
}

@article{Aggarwal2021UHF,
    author = "Aggarwal, Nancy and others",
    title = "{Challenges and opportunities of gravitational-wave searches at MHz to GHz frequencies}",
    eprint = "2011.12414",
    archivePrefix = "arXiv",
    primaryClass = "gr-qc",
    reportNumber = "CERN-TH-2020-185, HIP-2020-28/TH, DESY 20-195, CERN-TH-2020-185, HIP-2020-28/TH, DESY 20-195",
    doi = "10.1007/s41114-021-00032-5",
    journal = "Living Rev. Rel.",
    volume = "24",
    number = "1",
    pages = "4",
    year = "2021"
}

@article{Ringwald2021Thermometer,
    author = {Ringwald, Andreas and Sch{\"u}tte-Engel, Jan and Tamarit, Carlos},
    title = "{Gravitational Waves as a Big Bang Thermometer}",
    eprint = "2011.04731",
    archivePrefix = "arXiv",
    primaryClass = "hep-ph",
    reportNumber = "DESY 20-187, DESY-20-187, TUM-HEP-1293-20",
    doi = "10.1088/1475-7516/2021/03/054",
    journal = "JCAP",
    volume = {2021},
    number = {03},
    pages = "054",
    year = "2021"
}

@article{nakayama2019stochastic,
  title={Stochastic gravitational waves from particle origin},
  author={Nakayama, Kazunori and Tang, Yong},
  journal={Physics Letters B},
  volume={788},
  pages={341--346},
  year={2019},
  publisher={Elsevier},
  doi={10.1016/j.physletb.2018.11.023},
  eprint={arXiv:1810.04975},
  archivePrefix="arXiv",
  primaryClass="hep-ph"
}

@article{PandaX2025ER,
    author = "Zeng, Xinning and others",
    collaboration = "PandaX",
    title = "{Exploring New Physics with PandaX-4T Low Energy Electronic Recoil Data}",
    eprint = "2408.07641",
    archivePrefix = "arXiv",
    primaryClass = "hep-ex",
    doi = "10.1103/PhysRevLett.134.041001",
    journal = "Phys. Rev. Lett.",
    volume = "134",
    number = "4",
    pages = "041001",
    year = "2025"
}

@article{Ejlli2019ConversionLimits,
  author = {Ejlli, Aldo and Ejlli, Damian and Cruise, Adrian Mike and Pisano, Giampaolo and Grote, Hartmut},
  title = {Upper limits on the amplitude of ultra-high-frequency gravitational waves from graviton to photon conversion},
  journal = {Eur. Phys. J. C},
  volume = {79},
  pages = {1032},
  year = {2019},
  doi = {10.1140/epjc/s10052-019-7542-5},
  eprint = {1908.00232},
  archivePrefix = {arXiv}
}

@article{Liu2024Planetary,
  author = {Liu, Tao and Ren, Jing and Zhang, Chen},
  title = {Limits on High-Frequency Gravitational Waves in Planetary Magnetospheres},
  journal = {Phys. Rev. Lett.},
  volume = {132},
  pages = {131402},
  year = {2024},
  doi = {10.1103/PhysRevLett.132.131402},
  eprint = {2305.01832},
  archivePrefix = {arXiv}
}

@article{Dandoy2024NeutronStars,
  author = {Dandoy, Virgile and Bert{\'o}lez-Mart{\'i}nez, T. and Costa, Francesco},
  title = {High Frequency Gravitational Wave Bounds from Galactic Neutron Stars},
  journal = {JCAP},
  volume = {2024},
    number = {12},
  pages = {023},
  year = {2024},
  eprint = {2402.14092},
  archivePrefix = {arXiv},
  url = {https://arxiv.org/abs/2402.14092}
}

@article{Lella2024Galactic,
  author = {Lella, Alessandro and Calore, Francesca and Carenza, Pierluca and Mirizzi, Alessandro},
  title = {Constraining gravitational-wave backgrounds from conversions into photons in the Galactic magnetic field},
  journal = {Phys. Rev. D},
  volume = {110},
  pages = {083042},
  year = {2024},
  doi = {10.1103/PhysRevD.110.083042},
  eprint = {2406.17853},
  archivePrefix = {arXiv}
}

@article{Aggarwal2025Above10kHz,
  author = {Aggarwal, Nancy and others},
  title = {Challenges and opportunities of gravitational-wave searches above 10 {kHz}},
  journal = {Living Rev. Relativ.}, volume = {28}, pages = {10},
  doi = {10.1007/s41114-025-00060-5},
  year = {2025},
  eprint = {2501.11723},
  archivePrefix = {arXiv},
  url = {https://arxiv.org/abs/2501.11723}
}

@article{Gue2026Overlap,
  author={Jordan Gu{\'e} and Tom Krokotsch and Gudrid Moortgat-Pick},
  title={Covariant eigenmode overlap formalism for gravitational wave signals in electromagnetic cavities},
  journal={JCAP}, volume={2026}, number={08}, pages={058}, year={2026},
  doi={10.1088/1475-7516/2026/08/058}, eprint={2602.08507},
  archivePrefix={arXiv}, primaryClass={gr-qc}
}

@article{Berlin2022Microwave,
  author={Asher Berlin and Diego Blas and Raffaele {Tito D'Agnolo} and Sebastian A. R. Ellis and Roni Harnik and Yonatan Kahn and Jan Sch{\"u}tte-Engel},
  title={Detecting high-frequency gravitational waves with microwave cavities},
  journal={Phys. Rev. D}, volume={105}, pages={116011}, year={2022},
  doi={10.1103/PhysRevD.105.116011}, eprint={2112.11465},
  archivePrefix={arXiv}, primaryClass={hep-ph}
}

@article{ReinaValero2025RADES,
  author={Jos{\'e} Reina-Valero and Jose R. Navarro-Madrid and Diego Blas and Alejandro D{\'i}az-Morcillo and Igor {Garc{\'i}a Irastorza} and Benito Gimeno and Juan Monz{\'o}-Cabrera},
  title={High-frequency gravitational waves detection with the {BabyIAXO} haloscopes},
  journal={Phys. Rev. D}, volume={111}, pages={043024}, year={2025},
  doi={10.1103/PhysRevD.111.043024}
}

@article{Kim2026CAPP,
  author={Younggeun Kim and others},
  title={Search for high-frequency gravitational waves via re-analysis of cavity axion data},
  journal={Phys. Rev. D}, volume={113}, pages={072015}, year={2026},
  doi={10.1103/yqms-lznb}, eprint={2511.17817},
  archivePrefix={arXiv}, primaryClass={hep-ex}
}

@article{Berlin2023MechanicalBars,
  author={Asher Berlin and Diego Blas and Raffaele {Tito D'Agnolo} and Sebastian A. R. Ellis and Roni Harnik and Yonatan Kahn and Jan Sch{\"u}tte-Engel and Michael Wentzel},
  title={Electromagnetic cavities as mechanical bars for gravitational waves},
  journal={Phys. Rev. D}, volume={108}, pages={084058}, year={2023},
  doi={10.1103/PhysRevD.108.084058}, eprint={2303.01518},
  archivePrefix={arXiv}, primaryClass={hep-ph}
}

@article{Fischer2025MAGO,
  author={Lars Fischer and Bianca Giaccone and Ivan Gonin and Anna Grassellino and Wolfgang Hillert and Timergali Khabiboulline and Tom Krokotsch and Gudrid Moortgat-Pick and Andrea Muhs and Yuriy Orlov and Michel Paulsen and Krisztian Peters and Sam Posen and Oleg Pronitchev and Marc Wenskat},
  title={First characterisation of the {MAGO} cavity, a superconducting {RF} detector for {kHz--MHz} gravitational waves},
  journal={Class. Quantum Grav.}, volume={42}, pages={115015}, year={2025},
  doi={10.1088/1361-6382/add8da}, eprint={2411.18346},
  archivePrefix={arXiv}, primaryClass={gr-qc}
}

@misc{Dokuyucu2026MAGO,
  author={Can Dokuyucu and Bianca Giaccone and Tom Krokotsch and Giovanni Marconato and Krisztian Peters and Marc Wenskat and Julien Branlard and Vijay Chouhan and Ivan Gonin and Anna Grassellino and Wolfgang Hillert and Timergali Khabiboulline and Oleksandr Melnychuk and Gudrid Moortgat-Pick and Alexandr Netepenko and Sam Posen},
  title={Cryogenic {RF} characterization of the {MAGO} cavity for high-frequency gravitational-wave detection},
  year={2026}, eprint={2607.02476},
  archivePrefix={arXiv}, primaryClass={physics.ins-det}
}

@article{RomanoCornish2017,
  author = {Romano, Joseph D. and Cornish, Neil J.},
  title = {Detection methods for stochastic gravitational-wave backgrounds: a unified treatment},
  journal = {Living Rev. Relativ.}, volume = {20}, pages = {2}, year = {2017},
  doi = {10.1007/s41114-017-0004-1}, eprint = {1608.06889}, archivePrefix = {arXiv}
}

@article{PandaX2026nuDM,
  author = {Li, Tao and others}, collaboration = {PandaX},
  title = {Probing Scalar-Neutrino and Scalar-Dark-Matter Interactions with {PandaX-4T}},
  journal = {Phys. Rev. Lett.}, volume = {136}, pages = {241802}, year = {2026},
  doi = {10.1103/pn9y-g5k7}, eprint = {2511.13515}, archivePrefix = {arXiv}
}

@article{PandaX2025ALP,
  author = {Li, Tao and others}, collaboration = {PandaX},
  title = {Search for {MeV}-Scale Axionlike Particles and Dark Photons with {PandaX-4T}},
  journal = {Phys. Rev. Lett.}, volume = {134}, pages = {071004}, year = {2025},
  doi = {10.1103/PhysRevLett.134.071004}, eprint = {2409.00773}, archivePrefix = {arXiv}
}

@article{PandaX2026DoubleBeta,
  author = {Yuan, Zhe and others}, collaboration = {PandaX},
  title = {Precise {$^{136}$Xe} Double Beta Decay Measurement in {PandaX-4T} with Implications on the Nuclear Matrix Elements and Majorons},
  journal = {Phys. Rev. Lett.}, volume = {136}, pages = {162501}, year = {2026},
  doi = {10.1103/v4c6-h6l6}, eprint = {2512.04849}, archivePrefix = {arXiv}
}

@article{XENONnT2022SR0,
  title={Search for new physics in electronic recoil data from XENONnT},
  author={Aprile, E and Abe, K and Agostini, F and Ahmed Maouloud, S and Althueser, L and Andrieu, B and Angelino, E and Angevaare, JR and Antochi, Vasile C and Ant{\'o}n Martin, D and others},
  journal={Physical Review Letters},
  volume={129},
  number={16},
  pages={161805},
  year={2022},
  publisher={APS},
  doi={},
  eprint={2207.11330},
  archivePrefix={arXiv},
  primaryClass={hep-ex}
}

@article{donadi2021underground,
  title={Underground test of gravity-related wave function collapse},
  author={Donadi, Sandro and Piscicchia, Kristian and Curceanu, Catalina and Di{\'o}si, Lajos and Laubenstein, Matthias and Bassi, Angelo},
  journal={Nature Physics},
  volume={17},
  number={1},
  pages={74--78},
  year={2021},
  publisher={Nature Publishing Group},
  doi={10.1038/s41567-020-1008-4},
  eprint={1703.10055},
  archivePrefix={arxiv},
  primaryClass={quant-ph}
}

@article{Schoonjans2011xraylib,
  author = {Schoonjans, T. and Brunetti, A. and Golosio, B. and Sanchez del Rio, M. and
            Sol{\'e}, V. A. and Ferrero, C. and Vincze, L.},
  title = {The {xraylib} library for {X-ray}--matter interactions. Recent developments},
  journal = {Spectrochim. Acta B}, volume = {66}, pages = {776--784}, year = {2011},
  doi = {10.1016/j.sab.2011.09.011}
}

@article{Abe2021Atomic,
  author = {Abe, Tomohiro and Hamaguchi, Koichi and Nagata, Natsumi},
  title = {Atomic form factors and inverse {Primakoff} scattering of axion},
  journal = {Phys. Lett. B}, volume = {815}, pages = {136174}, year = {2021},
  doi = {10.1016/j.physletb.2021.136174}, eprint = {2012.02508}, archivePrefix = {arXiv}
}

@article{Cowan2011Asymptotic,
  author = {Cowan, Glen and Cranmer, Kyle and Gross, Eilam and Vitells, Ofer},
  title = {Asymptotic formulae for likelihood-based tests of new physics},
  journal = {Eur. Phys. J. C}, volume = {71}, pages = {1554}, year = {2011},
  doi = {10.1140/epjc/s10052-011-1554-0}, eprint = {1007.1727}, archivePrefix = {arXiv}
}

@misc{KortrightThompson,
  author = {Kortright, Jeffrey B. and Thompson, Albert C.},
  title = {{X-Ray} Emission Energies},
  howpublished = {{X-Ray Data Booklet}, Sec. 1.2, Tables 1-2 and 1-3, Lawrence Berkeley National Laboratory},
  year = {2009}, url = {https://xdb.lbl.gov/Section1/Sec_1-2.html}
}

\clearpage
\onecolumngrid
\setcounter{section}{0}
\setcounter{subsection}{0}
\setcounter{subsubsection}{0}
\setcounter{equation}{0}
\setcounter{figure}{0}
\setcounter{table}{0}
\setcounter{secnumdepth}{2}
\renewcommand{\thesection}{S\arabic{section}}
\renewcommand{\theequation}{S\arabic{equation}}
\renewcommand{\thefigure}{S\arabic{figure}}
\renewcommand{\thetable}{S\arabic{table}}
\renewcommand*{\theHequation}{supp.\arabic{equation}}
\renewcommand*{\theHfigure}{supp.\arabic{figure}}
\renewcommand*{\theHtable}{supp.\arabic{table}}
\renewcommand*{\theHsection}{supp.\arabic{section}}

\pdfbookmark[0]{Supplemental Material}{supplement}
\begin{center}
  \large\bfseries Supplemental Material for\\[3pt]
  Underground Experiments for High-Frequency Gravitational Waves
\end{center}
\raggedbottom
\setlength{\abovedisplayskip}{8pt plus 2pt minus 3pt}
\setlength{\belowdisplayskip}{8pt plus 2pt minus 3pt}
\setlength{\abovedisplayshortskip}{4pt plus 2pt}
\setlength{\belowdisplayshortskip}{6pt plus 2pt minus 2pt}
\renewcommand{\arraystretch}{1.13}

\noindent
The two figures in the Letter illustrate complementary regimes of gravitational-wave (GW) conversion in static electric fields. Figure~\ref{fig:unified} compiles the 90\% upper limits on characteristic strain $h_c$ across XENONnT SR0, PandaX-4T, and the underground LNGS HPGe detector using 1~keV, 4~keV, and 20~keV true-energy bands, respectively. Figure~\ref{fig:dipole} shows the idealized benchmark angular modulation and coherent power scaling for a uniform sphere of aligned electric dipoles. We first provide the inputs, detector responses, and statistical tests needed to reproduce the experimental limits, then derive the conversion and radiation formulas, and finally examine how photon transport and dipole alignment affect the observable signal.

\begin{table}[htbp]
\centering
\caption{Organization of this Supplemental Material.}
\begin{ruledtabular}
\begin{tabular}{lll}
Letter item & Topic & Supplemental location \\
\hline
Eqs.~\eqref{eq:cross}--\eqref{eq:dipole} & Induced radiation & Secs.~\ref{sec:maxwell}--\ref{sec:material} \\
Eqs.~\eqref{eq:counts}--\eqref{eq:count} & Signal model and counting & Sec.~\ref{sec:workflow} \\
Fig.~\ref{fig:unified}, Table~\ref{tab:summary}, Eqs.~\eqref{eq:xnt}--\eqref{eq:hpge} & PandaX-4T, XENONnT SR0, and HPGe limits & Secs.~\ref{sec:pandax-scan}--\ref{sec:hpge-scan} \\
Eq.~\eqref{eq:band} & Band-integrated strain $h_B$ & Sec.~\ref{sec:band-results}, Fig.~\ref{fig:band-limits} \\
Discussion, Fig.~\ref{fig:dipole} & Photon transport and dipole arrays & Secs.~\ref{sec:experiments}--\ref{sec:cavity-comparison} \\
Cosmological scale & Energy density and frequency overlap & Sec.~\ref{sec:cosmology} \\
\end{tabular}
\end{ruledtabular}
\end{table}

\section{From a GW spectrum to an experimental limit}
\label{sec:workflow}

Elastic conversion in a static electric field preserves frequency. A photon of true energy $E$ probes $f=E/\hP$, where $\hP$ is Planck's constant and $1~\mathrm{keV}/\hP=2.418\times10^{17}$~Hz (corresponding to a wavelength $\lambda=1.240~(\mathrm{keV}/E)$~nm). We assume a stationary, isotropic, unpolarized background. The one-sided strain power spectral density $S_h$ includes both polarizations and all incident directions, with $h_c^2(f)=fS_h(f)$~\cite{RomanoCornish2017}. All upper limits are pointwise. Each test places the signal in one true-energy band and sets it to zero elsewhere.

\subsection{Signal bandwidth and detector resolution}
\label{sec:band-strain}
The source occupies a band $B$ of width $\Delta E=\hP\Delta f$ centered at $E_j=\hP f_j$. The detector resolution determines how photons from $B$ populate reconstructed-energy bins. We select a window of these bins for each fit or count. We choose 1~keV bands for XENONnT SR0 (matching the released bin width), 4~keV bands for PandaX-4T (matching the released bin edges), and 20~keV bands for the LNGS HPGe detector. These widths specify the assumed GW spectrum rather than an intrinsic GW linewidth.

We report both the characteristic strain $h_j$ assumed constant in $B$ (denoting its 90\% upper limit equivalently by $h_{c,90}\equiv h_{j,90}$) and the strain $h_B$ integrated in quadrature over the band. With $f_\pm=E_\pm/\hP$, Eq.~\eqref{eq:band} of the Letter reads
\begin{equation}
 h_B^2
 =\int_{f_-}^{f_+} S_h(f)\,\dd f
   =\int_{f_-}^{f_+} h_c^2(f)\,\dd\ln f =h_j^2 L_B,\qquad
 L_B=\ln\frac{E_j+\Delta E/2}{E_j-\Delta E/2}.
 \label{eq:band-strain}
\end{equation}
The relation $h_B^2=h_j^2 L_B$ requires constant $h_c$ across the band. In the convention of Eq.~\eqref{eq:strain-psd}, $h_B^2$ is half the contribution to $\langle h_{ij}h_{ij}\rangle$. A sinusoid with peak amplitudes $h_+$ and $h_\times$ contributes $(|h_+|^2+|h_\times|^2)/2$. For a fixed finite band and flat $h_c$, the change of variable $h_{B,90}=\sqrt{L_B}\,h_{c,90}$ applies to both the counting and profile limits.

\subsection{Photon production and detection}
\label{sec:band-response}

For a spherical atom with nuclear charge $Ze$ and electron form factor $F_e$, we integrate Eq.~\eqref{eq:cross} of the Letter over outgoing directions (Sec.~\ref{sec:material}). With $t=\sin(\theta/2)$, $Q=2Et/(\hbar c)$, and $\dd\Omega=8\pi t\,\dd t$, we obtain
\begin{equation}
 \sigma_{\rm at}(E)
 =4\pi\alpha\ell_{\rm P}^2\int_0^1\frac{\dd t}{t}\,
   (1-t^2)[1+(1-2t^2)^2] \,[Z-F_e(2Et/(\hbar c))]^2 .
 \label{eq:sm-cross}
\end{equation}
Here $\alpha$ is the fine-structure constant and $\ell_{\rm P}^2=G\hbar/c^3$. For xenon ($Z=54$), germanium ($Z=32$), copper ($Z=29$), and lead ($Z=82$), we interpolate $Z-F_e$ as a function of $Q/(4\pi)=Et/(\hP c)$ using the \texttt{xraylib} Rayleigh tables~\cite{Schoonjans2011xraylib}. We impose neutrality at $Q=0$, use a shape-preserving cubic interpolant, and integrate over $t$ with eight Gauss--Legendre nodes between successive knots.

Let $\varepsilon_r(E)$ be the detection and selection efficiency in run $r$, and $P_{ri}(E)$ the conditional probability of reconstruction in bin $i$. Define $K_{ri}(E)=\sigma_{\rm at}(E)\varepsilon_r(E)P_{ri}(E)$. For $N_{{\rm at},r}$ atoms and live time $T_r$, Eq.~\eqref{eq:counts} of the Letter gives the expected signal for constant $h_c$ in $B$,
\begin{equation}
 s_{ri}=C_r h_B^2\,\overline K_{ri}(B),\qquad
 C_r=\frac{\pi c^3 N_{{\rm at},r} T_r}{4G\hP^2},\qquad
 \overline K_{ri}(B)=\frac{1}{L_B}\int_{E_-}^{E_+} K_{ri}(E)\,\dd E .
 \label{eq:band-template}
\end{equation}
For an arbitrary shape, $p_B(f)=h_c^2(f)/h_B^2$ integrates to unity over $\dd\ln f$ in $B$. The response becomes $\overline K_{ri}=\int_B p_B(f)E K_{ri}(E)\,\dd\ln f$.

For constant $h_c$ and smooth $K(E)$, expanding Eq.~\eqref{eq:band-template} about $E_j$ gives, with indices suppressed,
\begin{equation}
 \frac{\overline K}{E_j}
 = K_j+(\Delta E)^2\left(\frac{K_j''}{24}
       -\frac{K_j}{12 E_j^2}\right)+O((\Delta E)^4).
 \label{eq:band-curvature}
\end{equation}
Hence $s_{ri}\propto h_j^2\Delta E$ to leading order. For an unresolved signal in a fixed window, $h_{c,90}\propto(\Delta E)^{-1/2}$ while $h_{B,90}$ approaches a finite limit. Near a steep efficiency threshold or absorption edge the expansion can fail. We integrate the full response numerically over $E$ for $h_c$ and independently over $\ln E$ for $h_B$ (Sec.~\ref{sec:band-results}).

\subsection{Counting without background subtraction}

\begin{table}[t]
\centering
\caption{Counting benchmarks without background subtraction at reference strain $h_*=10^{-26}$ (or $h_*=10^{-27}$ for PandaX-4T at 2486~keV). Here $N$ is the observed event count in the stated reconstructed-energy window, $U_{90}(N)$ is the exact one-sided 90\% Poisson upper endpoint, and $S_*$ is the predicted signal count at $h_*$.}
\label{tab:sm-response}
\begin{ruledtabular}
\begin{tabular}{lcccccc}
Data set & $E_j$ [keV] & Window [keV] & $N$ & $U_{90}(N)$ & $S_*$ & $h_{j,90}^{\rm count}$ \\
\hline
XENONnT SR0 & 22.5 & 19--26 & 104 & 118.33 & 69.23 & $1.31\times10^{-26}$ \\
PandaX-4T & 290 & 276--304 & 2536 & 2601.76 & 834.23 & $1.77\times10^{-26}$ \\
PandaX-4T & 2486 & 2384--2588 & 1085 & 1128.44 & 16.83 & $8.19\times10^{-27}$ \\
HPGe LNGS & 1670 & 1660--1680 & 2 & 5.322 & 1.099 & $2.20\times10^{-26}$ \\
HPGe LNGS & 3790 & 3780--3800 & 0 & 2.303 & 0.770 & $1.73\times10^{-26}$ \\
\end{tabular}
\end{ruledtabular}
\end{table}

To obtain a background-independent benchmark for every target, we sum the $N$ observed events in a fixed reconstructed-energy window around $E_j$. For XENONnT SR0 and PandaX-4T (combining Runs~0 and 1), this window includes all bins centered within two resolution widths ($\pm2\sigma_j$) of $E_j$; for the LNGS HPGe detector, where the energy resolution ($\sigma\sim1$~keV) is much narrower than the 20~keV signal band, we count events directly inside the 20~keV band. Let $S_*$ be the expected signal in that window at reference characteristic strain $h_*$ (or $S_B$ at reference band-integrated strain $h_{B,*}$). The exact one-sided 90\% Poisson upper endpoint $U_{90}(N)$ for the total mean yields Eq.~\eqref{eq:count} of the Letter and its band-integrated counterpart,
\begin{equation}
 \sum_{k=0}^{N}\frac{e^{-U}U^k}{k!}=0.10,\qquad
 U=U_{90}(N)=\tfrac12\chi^2_{2(N+1),\,0.90},\qquad
 h_{c,90}^{\rm count}=h_*\sqrt{\frac{U_{90}(N)}{S_*}},\qquad
 h_{B,90}^{\rm count}=h_{B,*}\sqrt{\frac{U_{90}(N)}{S_B}}.
 \label{eq:sm-count}
\end{equation}
For any nonnegative background, the total mean bounds the signal mean from above. This guarantees at least 90\% pointwise coverage under the Poisson model at fixed efficiencies and energy response. Table~\ref{tab:sm-response} summarizes representative counting benchmarks across the three experiments.

\section{PandaX-4T strain limits}
\label{sec:pandax-scan}

\subsection{Data and signal model}

The PandaX Collaboration's
\href{https://pandax.sjtu.edu.cn/data-release/probing-scalar-neutrino-and-scalar-dark-matter-interactions-with-pandax-4t/}{public nuDM release}~\cite{PandaX2026nuDM}
(\href{https://creativecommons.org/licenses/by/4.0/}{CC BY 4.0})
contains single-site electronic-recoil spectra in 695 bins of width 4~keV from 20 to 2800~keV. For each run $r$ and bin $i$, we read the observed count $n_{ri}$ from \texttt{Data.csv} and the nominal background $b_{ri}$ from \texttt{bkg\_model.csv}. Runs~0 and 1 contain 164\,178 and 73\,882 events, respectively. Their fiducial masses and live times are $(625~\mathrm{kg},94.8~\mathrm{d})$ and $(621~\mathrm{kg},163.5~\mathrm{d})$~\cite{PandaX2025ALP,PandaX2026DoubleBeta}. Elastic conversion samples all isotopes, giving a natural-xenon exposure of 0.440~tonne~yr. The $37.8~\mathrm{kg\,yr}$ in Ref.~\cite{PandaX2026nuDM} refers specifically to $^{136}$Xe.

The 695 true-energy bands $B_j$ in Fig.~\ref{fig:unified} of the Letter have the same edges as the reconstructed bins. Each spans $\Delta f=9.672\times10^{17}$~Hz. The outer edges correspond to $4.836\times10^{18}$ and $6.770\times10^{20}$~Hz. The lowest tested center is 22~keV ($5.32\times10^{18}$~Hz). For constant $h_c=h_j$ within a band, $\Omega_{\rm GW}\propto f^2$ there. At reference strain $h_*=10^{-27}$, Eq.~\eqref{eq:band-template} gives
\begin{equation}
 s^{(j)}_{ri}
 =\frac{M_r T_r N_{\rm A}}{\mathcal M_{\rm Xe}}
   \frac{\pi c^3 h_*^2}{4G\hP^2}
   \int_{B_j}\!\dd E\,\sigma_{\rm Xe}(E)\,\varepsilon_r P_{ri}(E).
 \label{eq:pandax-template}
\end{equation}
Here $M_rT_r$ is the exposure, $\mathcal M_{\rm Xe}=0.131293~\mathrm{kg\,mol^{-1}}$, $N_{\rm A}$ is Avogadro's constant, and $\sigma_{\rm Xe}$ is Eq.~\eqref{eq:sm-cross} for xenon. We use seconds and joules in this expression.

We assume full energy deposition at a single site. The quality-cut efficiencies are $\varepsilon_0=0.9987$ and $\varepsilon_1=0.9975$. We integrate a unit-area Gaussian over bin $i$ to obtain $P_{ri}$. The released counts and backgrounds already include the detector response, so we smear only the new signal. For energies in keV the Gaussian mean and width obey
\begin{equation}
 \bar E_r=d_r E+e_r,\qquad
 \frac{\sigma_r}{\bar E_r}=\frac{a_r}{\sqrt{\bar E_r}}+b_r\bar E_r+c_r .
 \label{eq:pandax-resolution}
\end{equation}
The central values $(a_r,b_r,c_r,d_r,e_r)$ from Table~I of Ref.~\cite{PandaX2025ALP} are $(0.43,5\times10^{-6},-0.0007,0.9930,0.74)$ and $(0.45,5\times10^{-6},-0.0007,0.9989,1.25)$ for Runs~0 and 1. We retain losses outside the fitted window and test the extrapolation beyond 25--1050~keV in Sec.~\ref{sec:background-checks}.

\subsection{Observed, expected, and conservative limits}
\label{sec:pandax-likelihood}

For each center $E_j$ let $\sigma_j=\max_r\sigma_r(E_j)$ and let $W_j$ contain the bins whose reconstructed centers satisfy $|E_{{\rm rec},i}-E_j|\leq4\sigma_j$. We fit the two runs jointly with a common signal strength $A$ and a separate nonnegative background normalization $\beta_r$ in each run. The background shapes remain fixed within each window. The Poisson likelihood is
\begin{equation}
 \mathcal L_j(A,\boldsymbol\beta)=
 \prod_{r=0}^{1}\prod_{i\in W_j}\frac{\mu_{ri}^{n_{ri}}e^{-\mu_{ri}}}{n_{ri}!},
 \qquad
 \mu_{ri}=\beta_r b_{ri}+A s^{(j)}_{ri},\qquad
 A=(h_j/h_*)^2\geq0 .
 \label{eq:pandax-model}
\end{equation}
The observed limit uses the upper crossing $A_{90}\geq\widehat A$ of the profile likelihood ratio,
\begin{equation}
 q(A)=-2\ln\frac{\mathcal L_j(A,\widehat{\boldsymbol\beta}_A)}
 {\mathcal L_j(\widehat A,\widehat{\boldsymbol\beta})},
 \qquad q(A_{90})=[\Phi^{-1}(0.90)]^2\simeq1.642,\qquad
 h_{c,90}^{\rm prof}=h_*\sqrt{A_{90}} .
 \label{eq:pandax-upper}
\end{equation}
Hats denote maximum-likelihood estimates and the subscript $A$ indicates a fit at fixed signal strength. Here $\Phi$ is the standard normal cumulative distribution. This one-sided asymptotic construction~\cite{Cowan2011Asymptotic} gives a nominal 90\% limit. Coverage can differ near $A=0$ or for sparse counts. Neighboring tests share reconstructed bins, so the limits cannot be combined into a simultaneous bound on a broadband signal.

\begin{figure}[htbp]
 \centering
 \includegraphics[width=0.61\linewidth]{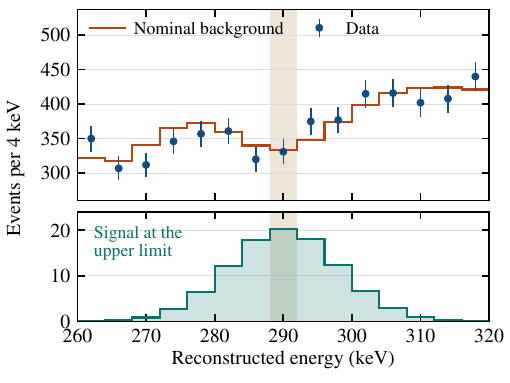}
 \caption{PandaX-4T near 290~keV. The upper panel shows the observed counts with $\sqrt n$ errors and the nominal background~\cite{PandaX2026nuDM}. We sum the runs here for display and fit them separately. The lower panel shows the expected signal at the observed upper limit. The shaded interval is the 4~keV true-energy band.}
 \label{fig:pandax-band}
\end{figure}

Figure~\ref{fig:pandax-band} illustrates the migration of photons across bins. At $h_*=10^{-27}$, the 288--292~keV band produces 9.06 photons. The signal model assigns 9.04 to the 260--320~keV fit window and only 1.80 to its central bin. The two runs contribute 2963 and 2554 observed events in the window. The fitted endpoint corresponds to 102 signal events, giving the 290~keV benchmark cited in the Letter,
\begin{equation}
 h_{c,90}^{\rm prof}=3.36\times10^{-27}
 \quad\text{at}\quad f_j=7.012\times10^{19}~\mathrm{Hz}.
 \label{eq:pandax-290}
\end{equation}

For comparison, we also compute the \emph{expected} limit by fitting the nominal means $b_{ri}$ as data with both normalizations free (the background-only Asimov fit), which yields $3.00\times10^{-27}$ at 290~keV and $1.47\times10^{-27}$ at 2486~keV.

The dotted blue curve in Fig.~\ref{fig:unified} of the Letter gives the \emph{conservative} counting limit. We sum the observed counts in the smaller $\pm2\sigma_j$ window and apply Eq.~\eqref{eq:sm-count} without background subtraction. At 290~keV, $N=2536$ and the expected signal at $h_*$ is 8.34 events, yielding $h_{c,90}^{\rm count}=1.77\times10^{-26}$.

\subsection{What changes when the background is fitted?}
\label{sec:background-checks}

We isolate the effect of fitting the background by fixing $\beta_0=\beta_1=1$ in Eq.~\eqref{eq:pandax-model} and keeping the signal template, window, separate runs, and likelihood threshold unchanged. Relative to this control, profiling tightens the limit in 258 of 695 bands, with a median relative shift $|h_{c,90}^{\rm prof}/h_{c,90}^{\rm fixed}-1|$ of 0.332.

At zero signal the fitted normalization in each window is
\begin{equation}
 \widehat\beta_r(0)=\frac{\sum_{i\in W_j}n_{ri}}{\sum_{i\in W_j}b_{ri}} .
 \label{eq:pandax-betahat}
\end{equation}
At 2486~keV the two runs give $1023/879.71=1.163$ and $1773/1636.32=1.084$. To see how this affects a localized signal, split the window into a core $|E_{{\rm rec},i}-E_j|\leq\sigma_j$ and the remaining sidebands. In Run~0 the observed-to-nominal count ratio is 1.105 in the core and 1.174 in the sidebands. In Run~1 the corresponding ratios are 0.950 and 1.110. The fitted background thus lies above the core counts in both runs. This leaves less room for additional signal and lowers the upper limit from $1.19\times10^{-27}$ to $6.27\times10^{-28}$.

At 290~keV the core ratios (1.042 and 0.961) slightly exceed the sideband ratios (1.027 and 0.951). Allowing each run to adjust its background weakens the limit from $2.06\times10^{-27}$ to $3.36\times10^{-27}$. These ratios illustrate the residuals; we use all bins in the fit and refit both normalizations at every $A$.

\paragraph{Likelihood threshold and event selection.}
Using a two-sided 90\% threshold ($q=2.71$) instead of the one-sided threshold ($q=1.642$) in Eq.~\eqref{eq:pandax-upper} would relax the strain limits by roughly $\sim12\%\text{--}28\%$ depending on the local best fit. A constant single-site fraction $\eta$ rescales the strain limit by $1/\sqrt{\eta}$; for instance, $\eta=0.96$ (approximating the value reported for a 1~MeV axionlike particle~\cite{PandaX2025ALP}) shifts the limit upward by 2.1\%.

\paragraph{Goodness of fit and response uncertainties.}
For $m$ bins per run the background-only deviance relative to a saturated model has $2m-2$ nominal degrees of freedom. The deviance per degree of freedom exceeds two in 67 windows. We retain these bands; elevated deviance flags possible local mismatches in the background shape and carries no assigned discovery significance. Replacing $4\sigma_j$ by $3\sigma_j$ or $5\sigma_j$ changes the limits by median absolute fractions of 10.6\% and 7.7\%, respectively.

Using the calibration and quality cuts in Table~I of the 20--2800~keV analysis~\cite{PandaX2026DoubleBeta} changes the limits by a median absolute fraction of 6.9\%. At 2486~keV the limit becomes $6.45\times10^{-28}$. These variations keep the response fixed within each fit. Partial escape and multisite Compton scattering can redistribute energy at MeV scales; Sec.~\ref{sec:xe-transport} describes the migration probabilities needed to incorporate them.

\section{XENONnT SR0 strain limits}
\label{sec:xenonnt-scan}

\subsection{Data set, efficiency, and energy resolution}
We analyze the public low-energy electronic-recoil spectrum from XENONnT Science Run~0 (SR0)~\cite{XENONnT2022SR0} with an exposure of $1.16~\mathrm{tonne\,yr}$ ($N_{\rm Xe}T = 1.68\times10^{35}~\mathrm{atom\,s}$ for natural xenon, molar mass $\mathcal M_{\rm Xe}=0.131293~\mathrm{kg\,mol^{-1}}$). The released data span 1--30~keV in 29 contiguous 1~keV bins, containing 433 observed events against 425.7 nominal background events. We scan 29 contiguous 1~keV true-energy bands centered at $E_j=1.5,2.5,\dots,29.5$~keV ($3.63\times10^{17}\text{--}7.13\times10^{18}$~Hz).

Assuming full single-site photon energy deposition, we compute the elastic atomic cross section $\sigma_{\rm Xe}(E)$ from Eq.~\eqref{eq:sm-cross} using the tabulated Rayleigh form factor of xenon~\cite{Schoonjans2011xraylib}. The total detection and selection efficiency $\varepsilon(E)$ is interpolated from the published SR0 curve~\cite{XENONnT2022SR0}, and the energy reconstruction probability $P_i(E)$ is modeled as a Gaussian integrated over bin $i$ with standard deviation
\begin{equation}
 \frac{\sigma(E)}{E}=\frac{0.310}{\sqrt{E/\mathrm{keV}}}+0.0037.
 \label{eq:xnt-resolution}
\end{equation}
Signal containment inside the 1--30~keV analysis window is 94.9\% for the 1--2~keV band, 99.8\% for 2--3~keV, and essentially 100\% at higher energies.

\subsection{Global profile-likelihood fit and coverage checks}
Because the published SR0 background model spans the entire 1--30~keV range with a single overall normalization $\beta\geq0$, we maximize the joint 29-bin Poisson likelihood at each fixed $h_j^2\geq0$, profiling $\beta$ across all bins. Under the background-only hypothesis ($h_j^2=0$), the fit yields $\hat\beta=1.0172$ with Poisson deviance $D=23.48$ for 28 degrees of freedom ($D/\mathrm{dof}=0.839$, $p=0.709$).

The one-sided 90\% upper limit $h_{c,90}^{\rm prof}$ is defined by $-2\ln[\mathcal L(h_j^2,\hat{\hat\beta})/\mathcal L_{\rm max}]=1.642$~\cite{Cowan2011Asymptotic}. Using 1500 toy Monte Carlo pseudoexperiments generated from the fitted background plus an injected signal at the Asimov sensitivity, we verify that the asymptotic threshold $q_{90}=1.642$ yields empirical frequentist coverages of 89.8\% at 2.5~keV, 89.7\% at 10.5~keV, and 89.7\% at 25.5~keV. Across the 29 bands, the observed profile limit improves from $4.65\times10^{-26}$ at 1.5~keV to $h_{c,90}^{\rm prof}=2.86\times10^{-27}$ at 22.5~keV ($5.440\times10^{18}$~Hz), closely tracking the Asimov expectation ($4.48\times10^{-27}$ at 22.5~keV, minimum $4.14\times10^{-27}$ at 27.5~keV; median observed-to-expected ratio 0.95). Conservative counting bounds without background subtraction range from $1.07\times10^{-25}$ at 1.5~keV down to $1.22\times10^{-26}$ at 28.5~keV. In the 20--30~keV overlap with PandaX-4T, the two liquid-xenon experiments agree closely (median $h_{c,90}^{\rm prof}=4.47\times10^{-27}$ in XENONnT SR0 versus $3.86\times10^{-27}$ in PandaX-4T).

\section{LNGS HPGe strain limits}
\label{sec:hpge-scan}

\subsection{Detector model and Monte Carlo efficiencies}
To probe GW conversion in an independent solid-state medium and extend coverage above the 2.8~MeV PandaX-4T endpoint, we analyze the low-background spectrum recorded underground at LNGS with a coaxial p-type HPGe spectrometer~\cite{donadi2021underground,donadi2021novel} over a live time $T=5.341736\times10^6$~s ($61.83$~d). The signal model sums the conversion yields from five apparatus components: the active Ge crystal ($1.98$~kg, active exposure $122.5~\mathrm{kg\,d}$), three concentric Cu structures (\texttt{Cu\_Inner}, \texttt{Cu\_Block}, and \texttt{Cu\_Shield}, totaling $408.1$~kg), and the inner Pb layer ($1.15$~kg). Each material uses its tabulated \texttt{xraylib} Rayleigh form factor~\cite{Schoonjans2011xraylib} and is weighted by a fifth-order polynomial full-energy-peak detection efficiency $\varepsilon_m(E)$ obtained from a dedicated Geant4 Monte Carlo simulation of the apparatus~\cite{donadi2021underground,donadi2021novel}, which already accounts for detector geometry, self-absorption, and photon transport into the active Ge crystal.

\subsection{Statistical regimes below and above 2.38~MeV}
We partition the 1.0--3.8~MeV spectrum (672 observed events in total) into 140 contiguous 20~keV true-energy bands centered from 1010 to 3790~keV ($2.44\times10^{20}\text{--}9.16\times10^{20}$~Hz). Energy smearing is modeled using the Gaussian width $\sigma(E)$ calibrated directly on prominent $\gamma$ lines in the experimental spectrum ($^{214}\mathrm{Pb}$ at 352~keV, $^{60}\mathrm{Co}$ at 1173 and 1332~keV, and $^{40}\mathrm{K}$ at 1461~keV), corresponding to $\mathrm{FWHM}=2.18$~keV at 1332~keV and $2.69$~keV at 2615~keV. Because the event rate drops sharply across this range, we adopt two statistical regimes separated at 2.38~MeV.

Between 1.00 and 2.38~MeV (69 bands, 629 events), we perform local profile-likelihood fits in a sliding window around each band center against the simulated background template with a free local normalization $\beta_0\geq0$. Background-only fits yield mean $D/\mathrm{dof}=1.11$ (median 1.05, maximum 1.61 at 1790~keV) and mean $\hat\beta_0=1.06$ (median 1.06), confirming good agreement between the simulated background and data. Because low bin counts cause departures from the asymptotic $\frac{1}{2}\chi^2_1$ distribution (where the nominal threshold $q=1.642$ under-covers to $\sim87\%$ above 1.4~MeV), we calibrate the 90\% threshold $q_{90}^{\rm cal}(E)=\max(1.642,q_{90}^{\rm toy})$ in each band using toy Monte Carlo pseudoexperiments (mean $q_{90}^{\rm cal}=1.83$, range 1.64--2.21) and apply the power-constrained limit (PCL) floor at the $-1\sigma$ expected sensitivity~\cite{Cowan2011PCL} (active in 7 of 69 bands, 10.1\%). The strongest HPGe bound is $h_{c,90}^{\rm HPGe}=1.11\times10^{-26}$ at 1670~keV ($4.038\times10^{20}$~Hz, median expected sensitivity $1.53\times10^{-26}$, conservative counting bound $2.20\times10^{-26}$).

Above 2.38~MeV (71 bands, 43 events, with 44 zero-count bands), background modeling becomes statistics-limited and we report exact one-sided Poisson counting bounds [Eq.~\eqref{eq:count} of the Letter] without background subtraction. Above the 2.8~MeV PandaX-4T endpoint, these background-free-dominated limits span $(1.59\text{--}2.74)\times10^{-26}$ and reach $1.73\times10^{-26}$ at 3790~keV ($9.164\times10^{20}$~Hz).

\section{Limits on band-integrated strain}
\label{sec:band-results}

\subsection{From characteristic strain to band-integrated strain}
\begin{figure}[htbp]
 \centering
 \includegraphics[width=0.95\linewidth]{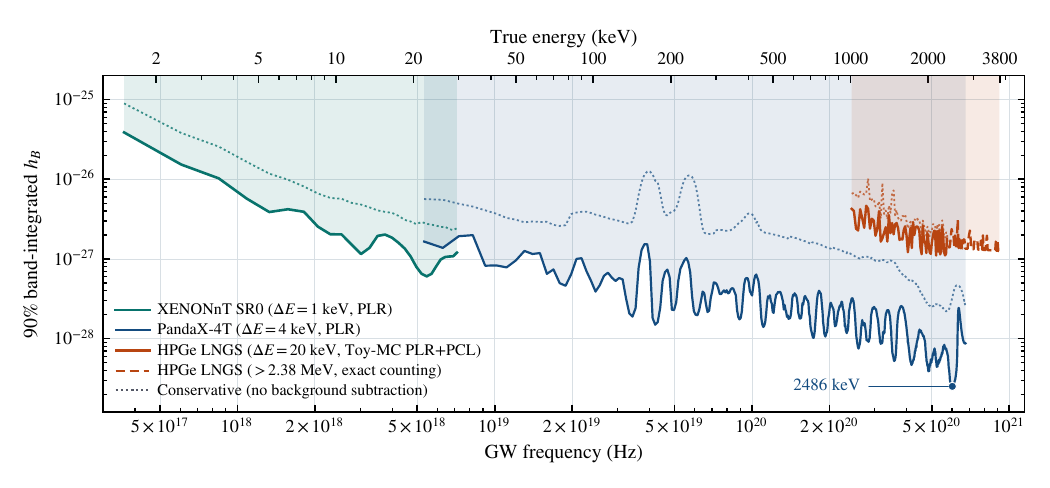}
 \caption{Combined pointwise 90\% upper limits on the band-integrated strain $h_B$ for XENONnT SR0 ($\Delta E=1$~keV, teal), PandaX-4T ($\Delta E=4$~keV, blue), and LNGS HPGe ($\Delta E=20$~keV, red), using the same data sets and signal models as Fig.~\ref{fig:unified} of the Letter.}
 \label{fig:band-limits}
\end{figure}

Figure~\ref{fig:band-limits} gives the 90\% upper limits on the band-integrated strain $h_B$ [Eq.~\eqref{eq:band} of the Letter] corresponding to all curves in Fig.~\ref{fig:unified} of the Letter. For constant $h_c=h_j$ in each band, $h_B = h_j\sqrt{L_B}$ with $L_B=\ln[(E_j+\Delta E/2)/(E_j-\Delta E/2)]$. Removing the leading $(\Delta E)^{-1/2}$ bandwidth scaling brings the three targets onto a common dimensionless amplitude scale: $h_{B,90}=6.04\times10^{-28}$ for XENONnT SR0 at 22.5~keV ($\Delta E=1$~keV), $3.945\times10^{-28}$ at 290~keV and $2.51\times10^{-29}$ at 2486~keV for PandaX-4T ($\Delta E=4$~keV), and $1.21\times10^{-27}$ at 1670~keV (reaching $1.10\times10^{-27}$ at 2150~keV and $1.26\times10^{-27}$ at 3790~keV) for LNGS HPGe ($\Delta E=20$~keV). Table~\ref{tab:band-results} summarizes these benchmark values alongside the conservative counting bounds.

\begin{table}[htbp]
\centering
\caption{Benchmark 90\%~C.L. limits on characteristic strain $h_{c,90}$, band-integrated strain $h_{B,90}$, and conservative counting band strain $h_{B,90}^{\rm count}$.}
\label{tab:band-results}
\begin{ruledtabular}
\begin{tabular}{lccccc}
Data set & $E_j$ [keV] & $\Delta E$ [keV] & $h_{c,90}$ & $h_{B,90}$ & $h_{B,90}^{\rm count}$ \\
\hline
XENONnT SR0 & 22.5 & 1 & $2.86\times10^{-27}$ & $6.04\times10^{-28}$ & $2.76\times10^{-27}$ \\
PandaX-4T & 290 & 4 & $3.36\times10^{-27}$ & $3.95\times10^{-28}$ & $2.07\times10^{-27}$ \\
PandaX-4T & 2486 & 4 & $6.27\times10^{-28}$ & $2.51\times10^{-29}$ & $3.29\times10^{-28}$ \\
HPGe LNGS & 1670 & 20 & $1.11\times10^{-26}$ & $1.21\times10^{-27}$ & $2.41\times10^{-27}$ \\
HPGe LNGS & 3790 & 20 & $1.73\times10^{-26}$ & $1.26\times10^{-27}$ & $1.26\times10^{-27}$ \\
\end{tabular}
\end{ruledtabular}
\end{table}

As a check on the normalization, we evaluate Eq.~\eqref{eq:band-template} directly in $h_B^2$ using 24-point Gauss--Legendre quadrature in $\ln E$ on each smooth interval for the PandaX-4T scan. The resulting limits agree with the conversion from $h_{j,90}$ to within $10^{-8}$ in relative terms for all 695 counting limits and $10^{-6}$ for all 695 nominal profile limits.

\subsection{A counting bound for unknown spectral shape}
\label{sec:shape}

Near a steep efficiency threshold (such as the 1--3~keV turn-on in XENONnT SR0) or an absorption edge, a single bandwidth and integrated strain can correspond to different expected event counts depending on how power is distributed within the band. To bound $h_B$ without choosing a spectral shape, fix the reconstructed window $W$ at the tested center. The response of this window at true energy $E$ is
\begin{equation}
 R_W(E)=\sum_r C_r E\sum_{i\in W}K_{ri}(E).
 \label{eq:window-response}
\end{equation}
With $C_r$ and $p_B$ as defined in Sec.~\ref{sec:band-response}, the expected signal is $h_B^2\int_B p_B(f)R_W(E)\,\dd\ln f$. Since $p_B$ is nonnegative and normalized, the integral cannot fall below the smallest response in the band. Any positive $R_{\rm low}\le\inf_{E\in B}R_W(E)$ gives the conservative counting limit
\begin{equation}
 h_{B,90}^{\rm any}=\sqrt{U_{90}(N)/R_{\rm low}} .
 \label{eq:shape}
\end{equation}
If the response vanishes anywhere in the band, the spectrum can concentrate there and evade a finite bound. The argument uses one total count in a predetermined window; a profile fit also uses the distribution of the signal over bins and requires a separate treatment.

To compute $R_{\rm low}$, we divide the true band into 32 equal subintervals, multiply lower bounds for the positive response factors on each subinterval, sum over exposures, and take the minimum. The tabulated charge deficit $Z-F_e$ is nondecreasing, so the left endpoint bounds $E\sigma_{\rm at}(E)$ from below. For Gaussian migration, the endpoint ranges of the mean and width define a rectangle; because the probability of falling in $W$ decreases with distance from the window midpoint at fixed width and has no interior minimum in width at fixed mean, its smallest value at the four corners bounds the window acceptance from below. Where the detector response is smooth across the band, this bound closely tracks the constant-$h_c$ counting limit: for example, for the 4~keV band at 290~keV in PandaX-4T, Eq.~\eqref{eq:shape} gives $h_{B,90}^{\rm any}=2.089\times10^{-27}$, within $1\%$ of the constant-$h_c$ counting limit $h_{B,90}^{\rm count}=2.074\times10^{-27}$. These results allow arbitrary redistribution of power within one band at fixed sky distribution and detector response, whereas a broadband limit requires a joint prediction for all affected bins.

\section{The electromagnetic source induced by a gravitational wave}
\label{sec:maxwell}

We derive the conversion amplitude for a prescribed electrostatic field~\cite{boughn1975electromagnetic,DeLogi:1977}. The calculation separates the coupling of the metric to the field from the response of the charges that sustain it. We use Gaussian units for the potentials and coordinate fields in this and the next section. We give absorbed and radiated powers and all cross sections in SI units.

Our conventions are $x^0=ct$, signature $(+---)$, $A^\mu=(\phi,\mathbf A)$, $J^\mu=(c\rho,\mathbf J)$, and $\Box=c^{-2}\partial_t^2-\nabla^2$. Spatial scalar products are Euclidean. We write $g_{\mu\nu}=\eta_{\mu\nu}+\gamma_{\mu\nu}$ and $\gamma=\eta^{\mu\nu}\gamma_{\mu\nu}$. In transverse-traceless (TT) gauge we define the strain $h_{ij}$ by
\begin{equation}
 \dd s^2=c^2\dd t^2-(\delta_{ij}+h_{ij})\dd x^i\dd x^j,
 \qquad \gamma_{ij}=-h_{ij}.
 \label{eq:conventions}
\end{equation}
The minus sign in $\gamma_{ij}=-h_{ij}$ fixes the phase convention for the induced field. An overall sign change leaves the power invariant.

For $F_{\mu\nu}=\partial_\mu A_\nu-\partial_\nu A_\mu$, Maxwell's inhomogeneous equation reads
\begin{equation}
 \partial_\mu(\sqrt{-g}F^{\mu\nu})
 =\frac{4\pi}{c}\sqrt{-g}J^\nu.
 \label{eq:covariant-maxwell}
\end{equation}
Write $A_\mu=A_\mu^{(0)}+a_\mu$, $J^\mu=J_{(0)}^\mu+\delta J^\mu$, and $f_{\mu\nu}=\partial_\mu a_\nu-\partial_\nu a_\mu$. Raising perturbation indices with $\eta$ and retaining terms through first order gives
\begin{align}
 g^{\mu\nu}&=\eta^{\mu\nu}-\gamma^{\mu\nu}+O(\gamma^2),\nonumber\\
 \sqrt{-g}&=1+\tfrac12\gamma+O(\gamma^2),\nonumber\\
 \sqrt{-g}F^{\mu\nu}&=F_{(0)}^{\mu\nu}+f^{\mu\nu}+\tfrac12\gamma F_{(0)}^{\mu\nu} -\gamma^\mu{}_{\alpha}F_{(0)}^{\alpha\nu}
 -\gamma^\nu{}_{\beta}F_{(0)}^{\mu\beta}+O(\gamma^2).
\end{align}
Subtracting $\partial_\mu F_{(0)}^{\mu\nu}=4\pi J_{(0)}^\nu/c$ then yields
\begin{align}
 \partial_\mu f^{\mu\nu}
 &=\frac{4\pi}{c}\left(\delta J^\nu+\tfrac12\gamma J_{(0)}^\nu\right)
 +\partial_\mu K^{\mu\nu},\label{eq:master_f}\\
 K^{\mu\nu}
 &=\gamma^\mu{}_{\alpha}F_{(0)}^{\alpha\nu}
 +\gamma^\nu{}_{\beta}F_{(0)}^{\mu\beta}
 -\tfrac12\gamma F_{(0)}^{\mu\nu}.
\end{align}
The term $\gamma J_{(0)}^\nu/2$ comes from the volume element in Eq.~\eqref{eq:covariant-maxwell}. Since $f^{\mu\nu}$ and $K^{\mu\nu}$ are antisymmetric, the divergence of Eq.~\eqref{eq:master_f} gives $\partial_\nu(\delta J^\nu+\gamma J_{(0)}^\nu/2)=0$, the linearized matter continuity equation. In Lorenz gauge, $\partial_\mu a^\mu=0$, the left side of Eq.~\eqref{eq:master_f} reduces to $\Box a^\nu$.

We now hold the charges fixed in TT coordinates, so $\delta J^\mu=0$, $\mathbf E^{(0)}=-\nabla\phi$, and $\mathbf B^{(0)}=0$. Section~\ref{sec:material} discusses the limits of this approximation. For a GW propagating along $+z$,
\begin{equation}
  h_{ij}(t,z)=\operatorname{Re}[H_{ij}e^{-\ii\omega t+\ii kz}],\qquad H=h_+e^++h_\times e^\times,\qquad k=\omega/c,
 \label{eq:plane-wave}
\end{equation}
where $e^+_{xx}=-e^+_{yy}=1$, $e^\times_{xy}=e^\times_{yx}=1$, and all other components vanish. Thus $e^A_{ij}e^{Bij}=2\delta^{AB}$. We use peak complex amplitudes and suppress the common factor $e^{-\ii\omega t}$ below.

In TT gauge $\gamma=0$. Using $F_{(0)}^{i0}=E_i^{(0)}$, we find $\partial_\mu K^{\mu0}=\partial_i(h_{ij}E_j^{(0)})$ and $\partial_\mu K^{\mu i}=-\partial_t(h_{ij}E_j^{(0)})/c$. These terms act as an effective charge and current with amplitudes
\begin{align}
 \rho_{\rm eff}&=-\frac{e^{\ii kz}}{4\pi}H_{ij}\partial_i\partial_j\phi,
 \label{eq:effective-charge-density}\\
 \mathbf J_{\rm eff}&=\frac{\ii\omega e^{\ii kz}}{4\pi}H\mathbf E^{(0)}.
 \label{eq:effective-current}
\end{align}
Transversality ($H_{zj}=0$) eliminates the derivative of $e^{\ii kz}$ in $\nabla\cdot\mathbf J_{\rm eff}$. The remaining term gives $\nabla\cdot\mathbf J_{\rm eff}=\ii\omega\rho_{\rm eff}$, as required by charge conservation. Because the background field is static, both sources oscillate at the incident GW frequency. This is the origin of the relation $E=\hP f$ used in the spectral analysis.

\section{Retarded fields of a static electric dipole}
\label{sec:retarded}

\subsection{Solution at arbitrary distance}

A point dipole with moment $\mathbf p$ has potential $\phi=\mathbf p\cdot\mathbf x/r^3=-\mathbf p\cdot\nabla(1/r)$, with $r=|\mathbf x|$. We solve for its induced fields before taking the radiation-zone limit. The outgoing Green function $G_k=e^{\ii k|\mathbf x-\mathbf x'|}/|\mathbf x-\mathbf x'|$ satisfies $(\nabla^2+k^2)G_k=-4\pi\delta^3(\mathbf x-\mathbf x')$. Equation~\eqref{eq:master_f} then gives the induced scalar and vector potentials
\begin{equation}
 \Phi=\int\dd^3x'G_k\rho_{\rm eff},
 \qquad \mathbf a=\frac1c\int\dd^3x'G_k\mathbf J_{\rm eff}.
 \label{eq:retarded-potentials}
\end{equation}
The dipole field extends to infinity. We define the monochromatic integrals by adiabatically switching on the incident wave. Since $H_{zj}=0$, both potentials follow from transverse derivatives of a single integral,
\begin{equation}
 U(\mathbf x)=\int\dd^3x'G_k(\mathbf x,\mathbf x')e^{\ii kz'}\phi(\mathbf x').
 \label{eq:def-U}
\end{equation}
Integration by parts, using $\partial'_iG_k=-\partial_iG_k$, yields
\begin{equation}
 \mathbf a=-\frac{\ii k}{4\pi}H\nabla_\perp U,
 \qquad \Phi=-\frac{1}{4\pi}H_{ij}\partial_i\partial_jU.
 \label{eq:potentials-U}
\end{equation}
These potentials satisfy the Lorenz condition $\nabla\cdot\mathbf a-\ii k\Phi=0$.

Let $V$ denote Eq.~\eqref{eq:def-U} with $\phi(\mathbf x')$ replaced by $1/r'$. Integrating the dipole derivative by parts now also differentiates the incident phase, giving
\begin{equation}
 U=-\mathbf p\cdot(\nabla-\ii k\hat{\mathbf z})V.
 \label{eq:U-from-V}
\end{equation}
Set $s=r-z$ and $V=e^{\ii kz}F(s)$. The identities $|\nabla s|^2=2s/r$, $\nabla^2s=2/r$, and $\partial_zs=-s/r$ reduce $(\nabla^2+k^2)V=-4\pi e^{\ii kz}/r$ to
\begin{equation}
 sF''+(1-\ii ks)F'=-2\pi.
\end{equation}
The equation for $Y=sF'$ is $Y'-\ii kY=-2\pi$. Regularity on the forward axis requires $Y(0)=0$, so
\begin{equation}
 F'(s)=\frac{2\pi\ii}{k}\frac{e^{\ii ks}-1}{s}.
\end{equation}
An additive constant in $F$ drops out of Eq.~\eqref{eq:U-from-V}. Since $\mathbf p\cdot\nabla s=[p_xx+p_yy-p_zs]/r$, the required solution is
\begin{equation}
 U=-\frac{2\pi\ii}{k}e^{\ii kz}
 \frac{e^{\ii k(r-z)}-1}{r(r-z)}
 [p_xx+p_yy-p_z(r-z)].
 \label{eq:U-exact}
\end{equation}
The ratio $(e^{\ii ks}-1)/s$ tends to $\ii k$ as $s\to0$, removing the apparent singularity on the forward axis away from the origin. Substitution gives $(\nabla^2+k^2)U=-4\pi e^{\ii kz}\phi$.

At the origin, the dipole field must include a contact term. With $\mathbf n=\mathbf x/r$, the distributional derivative of $1/r$ gives
\begin{equation}
 E_i^{(0)}=\operatorname{PV}\frac{3n_i(\mathbf p\cdot\mathbf n)-p_i}{r^3}
 -\frac{4\pi}{3}p_i\delta^3(\mathbf x).
 \label{eq:dipole-distribution}
\end{equation}
Here $\operatorname{PV}$ denotes the spherical principal value. Rotational symmetry fixes the contact term in $\partial_i\partial_j(1/r)$ to be proportional to $\delta_{ij}\delta^3(\mathbf x)$. Its trace must equal $-4\pi\delta^3(\mathbf x)$, which fixes the coefficient to $-4\pi/3$. This term ensures agreement between the real-space solution and the Fourier transform in Sec.~\ref{sec:angular}.

\subsection{From local fields to absorbed power}

Substitution of Eq.~\eqref{eq:potentials-U} into $\mathbf E=-\nabla\Phi+\ii k\mathbf a$ and $\mathbf B=\nabla\times\mathbf a$ yields
\begin{align}
 \mathbf E_\omega&=\frac1{4\pi}\nabla(H_{ij}\partial_i\partial_jU)
 +\frac{k^2}{4\pi}H\nabla_\perp U,\label{eq:E-exact}\\
 \mathbf B_\omega&=-\frac{\ii k}{4\pi}\nabla\times(H\nabla_\perp U).
 \label{eq:B-exact}
\end{align}
For $kr\ll1$, expand the two exponentials in Eq.~\eqref{eq:U-exact}. With $W=[p_xx+p_yy-p_z(r-z)]/r$, the first two terms are
\begin{equation}
 U=2\pi W+\ii\pi k(r+z)W+O(k^2r^2W).
 \label{eq:U-near}
\end{equation}
At fixed $r>0$ this gives $\mathbf E_\omega=\tfrac12\nabla(H_{ij}\partial_i\partial_jW)+O(k)$ and $\mathbf B_\omega=-\ii k\nabla\times(H\nabla_\perp W)/2+O(k^2)$. For a linearly polarized GW these leading terms are in quadrature. Their cycle-averaged Poynting flux vanishes, so the plane-wave relation between intensity and $|\mathbf E|^2$ fails in the near field.

To obtain a measured field we must also specify the observer. An observer with four-velocity $u^\mu=\dd x^\mu/(c\dd\tau)$, $u^\mu u_\mu=1$, and spatial tetrad $e_{\hat a}^{\ \mu}$ measures $E_{\hat a}=-F_{\mu\nu}e_{\hat a}^{\ \mu}u^\nu$. At first order, the tetrad, velocity, and detector position all vary, in addition to the field tensor. The resulting corrections can be of order $hF^{(0)}$ near the source~\cite{Ratzinger:2024}. At large distance $R$ the static dipole field falls as $R^{-3}$, so these terms leave the $R^{-1}$ radiative amplitude unchanged.

A calculation of detector absorption must impose the electromagnetic boundary conditions and include the material response. Averaging the work density $\mathbf j_{\rm ind}(t)\cdot\mathbf E_{\rm phys}(t)$ over a cycle gives, in SI units,
\begin{equation}
 P_{\rm abs}=\frac12\int_V\dd^3x\,
 \operatorname{Re}[\mathbf j_{\rm ind}\cdot\mathbf E_{\rm phys}^{*}].
 \label{eq:absorption}
\end{equation}
For a local scalar conductivity $\sigma_{\rm el}$ this becomes $\tfrac12\int_V \operatorname{Re}\sigma_{\rm el}\,|\mathbf E_{\rm phys}|^2\dd^3x$. At a distance of 10~m the condition $kR=1$ corresponds to $4.77$~MHz. A nearby MHz receiver may therefore require a local field calculation. At X-ray energies the wavelengths are microscopic, allowing a description in terms of photon transport between well-separated emission and absorption sites.

\section{Radiated power and interference between dipoles}
\label{sec:angular}

\subsection{Radiative amplitude and integrated power}

At $\mathbf x=R\mathbf n$, the leading term of the outgoing Green function is $e^{\ii kR}e^{-\ii k\mathbf n\cdot\mathbf x'}/R$. Combined with the incident phase $e^{\ii kz'}$, this selects the wave-vector transfer $\mathbf Q=k(\mathbf n-\hat{\mathbf z})$. With the Fourier convention $\widetilde g(\mathbf Q)=\int\dd^3x\,g(\mathbf x)e^{-\ii\mathbf Q\cdot\mathbf x}$, the identity $\nabla^2(1/r)=-4\pi\delta^3(\mathbf x)$ implies $\widetilde{1/r}=4\pi/Q^2$. Transforming Eq.~\eqref{eq:dipole-distribution} gives
\begin{equation}
 \widetilde{\mathbf E}^{(0)}(\mathbf Q)
 =-4\pi\frac{\mathbf Q(\mathbf p\cdot\mathbf Q)}{Q^2}.
\end{equation}
Inserting this transform into Eqs.~\eqref{eq:effective-current} and \eqref{eq:retarded-potentials} gives the far-field potential
\begin{equation}
 \mathbf a^{\rm ff}=-\frac{\ii k e^{\ii kR}}{R}
 \frac{\mathbf p\cdot(\mathbf n-\hat{\mathbf z})}{|\mathbf n-\hat{\mathbf z}|^2}H\mathbf n.
\end{equation}
The Lorenz condition gives $\Phi^{\rm ff}=\mathbf n\cdot\mathbf a^{\rm ff}$. The scalar potential thus cancels the longitudinal component of $\ii k\mathbf a^{\rm ff}$.

We now switch to SI units and allow an arbitrary GW propagation direction $\hat\Omega$. Define $\mathbf s=\mathbf n-\hat\Omega$, $s=|\mathbf s|$, and the transverse projector $\PT(\mathbf n)=I-\mathbf n\mathbf n^T$. Restoring $1/(4\pi\epsilon_0)$ in the dipole potential gives
\begin{equation}
 \mathbf E^{\rm ff}=\frac{k^2e^{\ii kR}}{4\pi\epsilon_0R}
 \frac{\mathbf p\cdot\mathbf s}{s^2}\PT H\mathbf n,
 \qquad \mathbf B^{\rm ff}=\frac1c\mathbf n\times\mathbf E^{\rm ff}.
 \label{eq:E-far}
\end{equation}
Here $R\to\infty$ at fixed nonzero scattering angle. Near the forward axis the expansion in $1/R$ is nonuniform and one must use Eq.~\eqref{eq:U-exact} at finite $R$. The angular integral of the dipole power remains finite.

Multiplying the cycle-averaged flux $\epsilon_0c|\mathbf E^{\rm ff}|^2/2$ by $R^2$ gives
\begin{equation}
 \frac{\dd P}{\dd\Omega_n}
 =\frac{\omega^4}{32\pi^2\epsilon_0c^3}
 \frac{|\mathbf p\cdot\mathbf s|^2}{s^4}
 |\PT H\mathbf n|^2.
 \label{eq:dP-dOmega}
\end{equation}
For $\hat\Omega=\hat{\mathbf z}$, let $\theta$ and $\varphi$ be the polar and azimuthal angles of $\mathbf n$, and $\mu=\cos\theta$. Using $|\PT H\mathbf n|^2=|H\mathbf n|^2-|\mathbf n\cdot H\mathbf n|^2$ gives
\begin{equation}
 |\PT H\mathbf n|^2
 =(1-\mu^2)(|h_+|^2+|h_\times|^2) -(1-\mu^2)^2|h_+\cos2\varphi+h_\times\sin2\varphi|^2.
 \label{eq:polarization-factor}
\end{equation}
The polarization factor contains only the zeroth and fourth azimuthal harmonics. The dipole factor contains harmonics of order at most two. Orthogonality therefore permits us to average the two factors separately. With $p_\perp^2=p_x^2+p_y^2$ and $p_\parallel=p_z$,
\begin{equation}
 \left\langle\frac{(\mathbf p\cdot\mathbf s)^2}{s^4}\right\rangle_\varphi
 =\frac{p_\perp^2(1+\mu)}{8(1-\mu)}+\frac{p_\parallel^2}{4}.
\end{equation}
The azimuthally averaged polarization factor is $(|h_+|^2+|h_\times|^2)(1-\mu^4)/2$. The remaining integrals are
\begin{align}
 \int_{-1}^1\!\dd\mu\,\frac{(1-\mu^4)(1+\mu)}{8(1-\mu)}&=\frac7{15},
 &\int_{-1}^1\!\dd\mu\,\frac{1-\mu^4}{4}&=\frac25.
\end{align}
Combining these factors yields
\begin{equation}
 P_{\rm rad}=\frac{\omega^4(|h_+|^2+|h_\times|^2)}{480\pi\epsilon_0c^3}
 (7p_\perp^2+6p_\parallel^2).
 \label{eq:total-power-SI}
\end{equation}
The total power depends on the dipole orientation relative to the incident wave but is independent of polarization at fixed $|h_+|^2+|h_\times|^2$. This agrees with the dipole cross section of Ref.~\cite{DeLogi:1977} after conversion from rationalized electromagnetic units. Section~\ref{sec:stochastic} derives the complementary result for fixed photon direction and an isotropic incident sky.

\subsection{Propagation phase and interference}
\label{sec:phase}

For a dipole at $\mathbf x_j$ and a receiver at $\mathbf x$, define $R_j=|\mathbf x-\mathbf x_j|$, $\mathbf n_j=(\mathbf x-\mathbf x_j)/R_j$, and $\mathbf s_j=\mathbf n_j-\hat\Omega$. The incident phase at the dipole is $k\hat\Omega\cdot\mathbf x_j$. Propagation to the receiver adds $kR_j$. For a polarization analyzer $\boldsymbol\epsilon_\lambda\perp\mathbf n_j$, Eq.~\eqref{eq:E-far} gives
\begin{equation}
 \mathcal E_{j\lambda}\propto
 \frac{\mathbf p_j\cdot\mathbf s_j}{R_j s_j^2}
 \boldsymbol\epsilon_\lambda^*\cdot\PT(\mathbf n_j)H\mathbf n_j\,
 e^{\ii k(R_j+\hat\Omega\cdot\mathbf x_j)}.
 \label{eq:phase-exact-path}
\end{equation}
For fixed incident and detected polarizations, reversing a real dipole shifts the phase by $\pi$. At $\mathbf p_j\cdot\mathbf s_j=0$ the amplitude vanishes and its phase is undefined. A continuous phase lag can arise from a complex polarization projection or a dissipative material response.

For an array of size $L$ observed along a common far-field direction $\mathbf n$, $R_j=R-\mathbf n\cdot\mathbf x_j+O(L^2/R)$. With $\mathbf Q=k(\mathbf n-\hat\Omega)$ the relative phase becomes
\begin{equation}
 \Delta\psi_{jl}=-\mathbf Q\cdot(\mathbf x_j-\mathbf x_l)
 +\arg b_{j\lambda}-\arg b_{l\lambda},
 \label{eq:relative-phase}
\end{equation}
where $b_{j\lambda}$ is the product of the two projection factors in Eq.~\eqref{eq:phase-exact-path}. Neglecting wavefront curvature requires $R\gg L$ and $kL^2/R\ll1$, as well as the radiation-zone condition for each dipole. For a centimeter-scale array viewed from a few centimeters away at X-ray wavelengths, the exact path lengths must be retained.

When the common-direction approximation holds, define $D_i(\mathbf Q)=\sum_jp_{j,i}e^{-\ii\mathbf Q\cdot\mathbf x_j}$. For a given incident mode, we sum the amplitudes feeding the same final state before squaring. This replaces $p_ip_l$ in Eq.~\eqref{eq:dP-dOmega} by
\begin{equation}
 C_{il}(\mathbf Q)=\langle D_iD_l^*\rangle
 =\sum_{j,m}\langle p_{j,i}p_{m,l}e^{-\ii\mathbf Q\cdot(\mathbf x_j-\mathbf x_m)}\rangle.
 \label{eq:structure-tensor}
\end{equation}
Terms with $j=m$ add in power. Terms with $j\ne m$ encode interference. For independent isotropic orientations uncorrelated with position, $\langle p_{j,i}p_{m,l}\rangle=\delta_{jm}\delta_{il}p_0^2/3$ and $C_{il}=Np_0^2\delta_{il}/3$. For $N$ identical, aligned dipoles with equal phases, $C_{il}=N^2p_ip_l$. Section~\ref{sec:mhz-array} examines how the finite extent of an array limits this enhancement.

A common phase cancels in the photon number, including the phase shift from reversing all dipoles together. The XENONnT SR0, PandaX-4T, and LNGS HPGe spectra provide neither a phase reference nor polarization information. Only interference effects that survive in the intensity could affect those spectra.

\section{Stochastic strain, the angular power spectrum, and photon counts}
\label{sec:stochastic}

We now average over an incident GW background while retaining the outgoing photon direction. To fix the normalization in Eq.~\eqref{eq:psd} of the Letter, expand the real strain in signed frequencies,
\begin{equation}
 h_{ij}(t,\mathbf x)=\sum_A\int_{-\infty}^{\infty}\!\dd f\int\!\dd\Omega\,
 h_A(f,\Omega)e^A_{ij}(\Omega) e^{-2\pi\ii f(t-\hat\Omega\cdot\mathbf x/c)}.
\end{equation}
Here $\hat\Omega$ denotes the GW propagation direction $\hat{\mathbf k}$ of the Letter and $h_A(-f,\Omega)=h_A(f,\Omega)^*$. For a stationary, isotropic, and unpolarized background, we define the one-sided strain power spectral density $S_h$ summed over polarizations and integrated over the sky~\cite{RomanoCornish2017} by
\begin{equation}
 \langle h_A(f,\Omega)h_B^*(f',\Omega')\rangle
 =\frac{S_h(|f|)}{16\pi}\delta_{AB}\delta(f-f')\delta^2(\Omega,\Omega').
 \label{eq:strain-psd}
\end{equation}
The two signs of $f$ and the polarization normalization give $\langle\dot h_{ij}\dot h_{ij}\rangle=2\int_0^\infty\dd f\,(2\pi f)^2S_h(f)$. With the averaged GW energy density $\rho_{\rm GW}=c^2\langle\dot h_{ij}\dot h_{ij}\rangle/(32\pi G)$~\cite{maggiore2008gravitational} and critical energy density $\rhoc=3H_0^2c^2/(8\pi G)$, we obtain
\begin{equation}
 \Omega_{\rm GW}(f)\equiv\frac{1}{\rhoc}\frac{\dd\rho_{\rm GW}}{\dd\ln f}
 =\frac{2\pi^2f^3}{3H_0^2}S_h(f).
 \label{eq:Omega-Sh}
\end{equation}
Equivalently, in terms of the dimensionless characteristic strain $h_c$,
\begin{equation}
 h_c^2(f)=fS_h(f),\qquad \Omega_{\rm GW}(f)=\frac{2\pi^2f^2}{3H_0^2}h_c^2(f).
 \label{eq:Omega-hc}
\end{equation}
Writing $H_0=100h_{100}$ km s$^{-1}$ Mpc$^{-1}$ gives
\begin{equation}
 h_c(f)=1.26\times10^{-18}\left(\frac{\mathrm{Hz}}{f}\right)
 \sqrt{\Omega_{\rm GW}(f)h_{100}^2}.
 \label{eq:hc-normalization}
\end{equation}
We take $h_{100}=0.674$ for numerical estimates. The strain variance in a band is $\int_B S_h\,\dd f=\int_B h_c^2\,\dd\ln f$, as used in Eq.~\eqref{eq:band} of the Letter.

\subsection{The angular quadrupole for an isotropic sky}

A sinusoid of peak amplitude $h_0$ has variance $|h_0|^2/2$. To average a monochromatic power $C|h_0|^2$ over the background, we therefore multiply $2C$ by the strain variance in each mode. Equation~\eqref{eq:strain-psd} assigns a one-sided variance $S_h(f)\dd f\,\dd\Omega/(8\pi)$ to each polarization. Summing Eq.~\eqref{eq:dP-dOmega} over the two polarizations and integrating over incident directions gives
\begin{equation}
 \frac{\dd^2\langle P\rangle}{\dd f\,\dd\Omega_n}
 =\frac{\omega^4S_h(f)}{128\pi^3\epsilon_0c^3}
 p_ip_j\,\mathcal J_{ij}(\mathbf n),
 \label{eq:sky-mean-power}
\end{equation}
where $\omega=2\pi f$ and
\begin{equation}
 \mathcal J_{ij}=\int\dd\Omega\,
 \frac{s_is_j}{s^4}[1-(\mathbf n\cdot\hat\Omega)^4].
\end{equation}
Choose $\mathbf n$ as the polar axis and set $\mu=\mathbf n\cdot\hat\Omega$. Then $s_z^2/s^4=1/4$ and the azimuthal average of $s_x^2/s^4$ is $(1+\mu)/[8(1-\mu)]$. The integrals in Sec.~\ref{sec:angular} give $\mathcal J_{zz}=4\pi/5$ and $\mathcal J_{xx}=\mathcal J_{yy}=14\pi/15$. In tensor form, $\mathcal J_{ij}=(2\pi/15)(7\delta_{ij}-n_in_j)$. This yields Eq.~\eqref{eq:dipole} of the Letter,
\begin{equation}
 \frac{\dd^2\langle P\rangle}{\dd f\,\dd\Omega_n}
 =\frac{\omega^4S_h(f)}{960\pi^2\epsilon_0c^3}
 [7p^2-(\mathbf p\cdot\mathbf n)^2].
 \label{eq:isotropic-sky-pattern}
\end{equation}
For dipoles that emit incoherently, replace $p_ap_b$ by $T_{ab}=\sum_j\langle p_{j,a}p_{j,b}\rangle$. Separating $T_{ab}=\delta_{ab}\operatorname{Tr}T/3+\mathcal Q_{ab}$ gives the angular factor $(20/3)\operatorname{Tr}T-n_an_b\mathcal Q_{ab}$. Only the traceless part $\mathcal Q$ contributes to the quadrupole. Isotropic orientations set $\mathcal Q=0$, whereas equal numbers of parallel and antiparallel dipoles retain the full quadrupole even with zero net moment. In a coherent array such opposite moments can cancel at the amplitude level, as Eq.~\eqref{eq:structure-tensor} shows.

Consider two narrow channels with equal acceptance and energy response, one perpendicular and one parallel to the alignment axis. Equation~\eqref{eq:isotropic-sky-pattern} gives their signal rates in the ratio $7{:}6$, hence
\begin{equation}
 \mathcal A_{\perp\parallel}(E)
 =\frac{r_\perp(E)-r_\parallel(E)}{r_\perp(E)+r_\parallel(E)}
 =\frac1{13}.
 \label{eq:alignment-asymmetry}
\end{equation}
A $90^\circ$ rotation of the dipoles in the plane of the two fixed channels interchanges their rates, reversing the sign of the difference in a fixed channel order. Reversing all dipoles or rotating the target and receivers together leaves both rates unchanged for an isotropic sky. For finite channels one must average $n_an_b$ over the acceptance (Sec.~\ref{sec:experiments}).

Using $\int n_in_j\dd\Omega_n=4\pi\delta_{ij}/3$ gives $\dd\langle P\rangle/\dd f=\omega^4p^2S_h/(36\pi\epsilon_0c^3)$, independent of the dipole axis. To convert the directional spectrum to a photon rate per unit energy we divide by $E=\hP f=\hbar\omega$ and include the Jacobian $\dd f/\dd E=1/\hP$,
\begin{equation}
 \frac{\dd^2\dot N_\gamma}{\dd E\,\dd\Omega_n}
 =\frac1{\hP E}\left.\frac{\dd^2\langle P\rangle}{\dd f\,\dd\Omega_n}\right|_{f=E/\hP}.
 \label{eq:photon-spectrum}
\end{equation}

\subsection{Counts from independent permanent dipoles}
\label{sec:ideal-dipole-counts}

Consider $N_m$ independent dipoles of magnitude $p_m$ for each species $m$, observed for a live time $T$. For isotropic orientations $\langle(\mathbf p\cdot\mathbf n)^2\rangle=p^2/3$. Let $\bar\epsilon_m(E)$ be the event acceptance averaged over emission positions and directions. Substituting $S_h=\hP h_c^2/E$ in Eq.~\eqref{eq:photon-spectrum} and integrating over $\mathbf n$ gives
\begin{equation}
 \frac{\dd N_{\rm dip}}{\dd E}
 =\frac{TE^2h_c^2(E)}{36\pi\epsilon_0c^3\hbar^4}
 \sum_m N_m p_m^2\bar\epsilon_m(E),
 \label{eq:ideal-dipole-counts}
\end{equation}
where $h_c(E)$ abbreviates $h_c(f=E/\hP)$. For a model consisting of opposite charges $\pm Z_me$ separated by $r_m$, the dipole magnitude is $p_m=Z_me r_m$. With $\alpha=e^2/(4\pi\epsilon_0\hbar c)$ this gives
\begin{equation}
 \frac{\dd N_{\rm dip}}{\dd E}
 =\frac{\alpha TE^2h_c^2(E)}{9c^2\hbar^3}
 \sum_m N_m Z_m^2r_m^2\bar\epsilon_m(E).
 \label{eq:ideal-Zr-counts}
\end{equation}
The factor $1/9$ includes the conversion from peak amplitude to one-sided strain power. This example illustrates the response of ideal dipoles in the long-wavelength limit.

An isotropic ensemble of permanent dipoles has a nonzero mean squared moment. A spherical atomic state instead has a vanishing elastic dipole matrix element. Elastic conversion remains possible through the full charge form factor derived in Sec.~\ref{sec:material}. Inelastic contributions require transition matrix elements and a sum over final states.

\subsection{The equivalent scattering description}
\label{sec:cross-section}

For a monochromatic plane wave, cycle averaging gives the incident energy flux $F_g=c\rho_{\rm GW}=c^3\omega^2(|h_+|^2+|h_\times|^2)/(32\pi G)$. Dividing Eq.~\eqref{eq:dP-dOmega} by this flux gives
\begin{equation}
 \frac{\dd\sigma}{\dd\Omega_n}
 =\frac{G\omega^2}{\pi\epsilon_0c^6}
 \frac{|\mathbf p\cdot\mathbf s|^2}{s^4}
 \frac{|\PT H\mathbf n|^2}{|h_+|^2+|h_\times|^2}.
 \label{eq:dipole-cross-section}
\end{equation}
The total cross section is $\sigma=G\omega^2(7p_\perp^2+6p_\parallel^2)/(15\epsilon_0c^6)$. The factor $G$ enters through the incident flux and cancels from the radiated power at fixed strain. In the weak, elastic conversion limit, the same matrix element determines the single-graviton cross section~\cite{DeLogi:1977}. A number-flux description therefore applies even for low occupation of the incident modes.

Let $\mathcal P(E,\Omega,t)$ describe the angular distribution of GW energy, with $\int\mathcal P\dd\Omega=1$, and write $\Omega_{\rm GW}(E)$ for $\Omega_{\rm GW}(f=E/\hP)$. Since $\dd\ln E=\dd\ln f$, the spectral energy density per unit solid angle is $\rhoc\Omega_{\rm GW}(E)\mathcal P/E$. Multiplying by $c/E$ gives the directional graviton flux. The outgoing photon rate is then
\begin{equation}
 \frac{\dd^2\dot N_\gamma}{\dd E\,\dd\Omega_n}
 =\frac{c\rhoc\Omega_{\rm GW}(E)}{E^2} \int\dd\Omega\,\mathcal P(E,\Omega,t)
 \frac{\dd\sigma(E,\Omega\to\mathbf n)}{\dd\Omega_n}.
 \label{eq:flux-to-rate}
\end{equation}
For an unpolarized sky we average the cross section over the two incident polarizations. Setting $\mathcal P=1/(4\pi)$ and using Eq.~\eqref{eq:Omega-hc} recovers the dipole spectrum in Eq.~\eqref{eq:photon-spectrum}.

\section{Elastic conversion in screened atomic fields}
\label{sec:material}

The X-ray and $\gamma$-ray analyses require the full charge distribution. In SI units, Gauss's law and $\nabla\times\mathbf E^{(0)}=0$ imply $\widetilde{\mathbf E}^{(0)}=-\ii\mathbf Q\widetilde\rho(\mathbf Q)/(\epsilon_0Q^2)$ for a prescribed static charge density $\rho$. Substituting this field into the retarded solution as in Sec.~\ref{sec:angular} yields
\begin{equation}
 \mathbf E^{\rm ff}
 =\frac{\ii k^3e^{\ii kR}}{4\pi\epsilon_0R}
 \frac{\widetilde\rho(\mathbf Q)}{Q^2}\PT H\mathbf n.
 \label{eq:charge-form-amplitude}
\end{equation}
For a neutral source of radius $a$, the expansion at $Qa\ll1$ starts with $\widetilde\rho(\mathbf Q)=-\ii\mathbf p\cdot\mathbf Q+O(Q^2)$, recovering Eq.~\eqref{eq:E-far} when the source has a permanent dipole. For arbitrary $Q$, we divide the radiated power by $F_g$ and average over incident polarizations. Using $\langle|\PT H\mathbf n|^2/(|h_+|^2+|h_\times|^2)\rangle=(1-\mu^4)/2$ gives Eq.~\eqref{eq:cross} of the Letter,
\begin{equation}
 \frac{\dd\sigma_{\rm stat}}{\dd\Omega_n}
 =\frac{G|\widetilde\rho(\mathbf Q)|^2}{8\pi\epsilon_0c^4}
 \frac{(1+\mu)(1+\mu^2)}{1-\mu},
 \qquad \mu=\mathbf n\cdot\hat\Omega.
 \label{eq:static-atom-kernel}
\end{equation}
For an isotropic background, the incident spectral energy flux from $\dd\Omega$ is $(c/4\pi)(\dd\rho_{\rm GW}/\dd f)\,\dd\Omega$. Integrating the converted power over incident directions gives Eq.~\eqref{eq:power} of the Letter,
\begin{equation*}
 \frac{\dd^2\langle P_\gamma\rangle}{\dd f\,\dd\Omega_n}
 =c\,\frac{\dd\rho_{\rm GW}}{\dd f}
   \int\frac{\dd\Omega}{4\pi}\,\frac{\dd\sigma_{\rm stat}}{\dd\Omega_n}
 =\frac{\pi c^3 f^2 S_h(f)}{4G}
   \int\frac{\dd\Omega}{4\pi}\,\frac{\dd\sigma_{\rm stat}}{\dd\Omega_n}.
\end{equation*}
For a spherical atom, Eq.~\eqref{eq:static-atom-kernel} depends on the two directions only through $\mu$. The angular average is therefore $\sigma_{\rm at}/(4\pi)$ for every outgoing direction. Integrating over $\mathbf n$ gives Eq.~\eqref{eq:total-power} of the Letter,
\begin{equation}
 \frac{\dd\langle P_\gamma\rangle}{\dd f}
 =c\,\sigma_{\rm at}(\hP f)\frac{\dd\rho_{\rm GW}}{\dd f}
 =\frac{\pi c^3 f^2}{4G}\,\sigma_{\rm at}(\hP f)S_h(f).
 \label{eq:atomic-spectrum}
\end{equation}
To obtain the photon spectrum per atom, divide by $E=\hP f$, change variables using $\dd f=\dd E/\hP$, and substitute $fS_h=h_c^2$. This gives
\begin{equation*}
 \frac{\dd\dot N_\gamma}{\dd E}
 =\frac{\pi c^3}{4G\hP^2}\,\sigma_{\rm at}(E)\,h_c^2(E/\hP).
\end{equation*}
Multiplying by the number of atoms and live time and integrating over the true band $B$ with the selection efficiency and bin probability yields Eq.~\eqref{eq:counts} of the Letter and the template in Eq.~\eqref{eq:band-template}.

\subsection{Screening and the range of the dipole approximation}

For an isolated point charge, $\widetilde\rho=q$, and the forward angular integral diverges logarithmically~\cite{boughn1975electromagnetic}. Atomic screening regulates this divergence. A pointlike nucleus of charge $Ze$ surrounded by a spherical electron number density $n_e(r)$ has
\begin{equation}
 \widetilde\rho(Q)=e[Z-F_e(Q)],\qquad F_e(Q)=4\pi\int_0^\infty\dd r\,r^2n_e(r)\frac{\sin Qr}{Qr}.
 \label{eq:atomic-form-factor}
\end{equation}
Neutrality fixes $F_e(0)=Z$. Expanding the sine gives $\widetilde\rho=eZQ^2\langle r^2\rangle_e/6+O(Q^4)$, where $\langle r^2\rangle_e=Z^{-1}\int r^2n_e\,\dd^3x$. Since $Q^2=2k^2(1-\mu)$, the differential cross section vanishes as $1-\mu$ in the forward limit. At larger transfers, $F_e$ decreases and the nuclear contribution can scale as $Z^2$ while the nucleus remains unresolved.

For a source of radius $a$, the dipole expansion requires $Qa\ll1$. The largest wave-vector transfer is $Q=2E/(\hbar c)$. With $a=10^{-10}$~m, $ka=0.507(E/{\rm keV})$. The dipole expansion is already marginal for backward scattering at 1~keV. All three underground data sets probe energies at or above 1~keV, so we retain the tabulated electron form factors throughout. The photon energy alone cannot establish that the charges respond as free particles. Calculations of radiation induced by collapse noise~\cite{donadi2021novel,piscicchia2024x} involve a different interaction and cannot fix the response to a GW.

\subsection{Binding and induced currents}

So far we have held the charges fixed in TT coordinates and neglected recoil. Binding can also induce a matter current in Eq.~\eqref{eq:master_f}. Consider, for illustration, a mechanical mode of equilibrium length $r_0$ along a unit vector $\mathbf u$ in a local proper frame. In the long-wavelength limit, the tidal acceleration is $r_0\ddot h_{uu}/2$, where $h_{uu}=u_iu_jh_{ij}$. With restoring frequency $\omega_0$ and damping rate $\Gamma$, the displacement obeys $\ddot x+2\Gamma\dot x+\omega_0^2x=r_0\ddot h_{uu}/2$. Its harmonic response is
\begin{equation}
 x_\omega=-\frac{r_0\omega^2h_{uu,\omega}}{2(\omega_0^2-\omega^2-2\ii\Gamma\omega)}.
\end{equation}
For $\omega\ll\omega_0$, the physical displacement is suppressed by $(\omega/\omega_0)^2$ relative to $r_0h_{uu,\omega}/2$. The induced matter current and the metric coupling must be evaluated in the same frame and their amplitudes added for each final state. A coordinate displacement alone cannot determine the measured response. This mechanical mode illustrates the role of binding. An atomic calculation would require matrix elements for the relevant states, with probabilities summed over distinguishable final states.

In Sec.~\ref{sec:experiments}, $\dd\sigma_{\rm mat}/\dd\Omega_n$ denotes the elastic conversion cross section per center in the material. For all three underground data sets we use Eq.~\eqref{eq:static-atom-kernel} for one screened atom and sum the rates over atoms. The limits are conditional on this elastic description. They assume neither permanent atomic moments nor coherent emission from different atoms.

\section{Photon transport and detector response}
\label{sec:experiments}

\subsection{From emission to selected events}

Absorption inside the target plays complementary roles across the three experiments: in the large liquid-xenon volumes of XENONnT SR0 and PandaX-4T it retains the photon's energy in the active medium, whereas in the LNGS HPGe setup photons converted in the surrounding passive Cu and Pb shielding are attenuated before reaching the active Ge crystal. We now make explicit how the response used in Eq.~\eqref{eq:counts} of the Letter follows from the distribution of emission points, photon directions, and interaction histories.

For independent centers of number density $n_c(\mathbf x)$, Eq.~\eqref{eq:flux-to-rate} gives the photon emissivity per unit volume, time, energy, and outgoing solid angle,
\begin{equation}
 j_\gamma(E,\mathbf x,\mathbf n,t)
 =\frac{c\rhoc\Omega_{\rm GW}(E)}{E^2}n_c(\mathbf x) \int\dd\Omega\,\mathcal P(E,\Omega,t)
 \frac{\dd\sigma_{\rm mat}(E,\mathbf x,\Omega\to\mathbf n)}{\dd\Omega_n}.
 \label{eq:emissivity}
\end{equation}
We neglect attenuation of the incident GW and write $\Omega_{\rm GW}(E)$ for $\Omega_{\rm GW}(E/\hP)$. Equation~\eqref{eq:emissivity} assumes that intensities add. Coherent sources require summing the amplitudes for each incident mode before computing the detected power (Sec.~\ref{sec:mhz-array}).

Let $\mathcal D_{di}(E,\mathbf x,\mathbf n,t)$ be the probability that a photon produces a selected event in channel or position bin $d$ and reconstructed-energy bin $i$. The response includes geometry, transport, energy reconstruction, selection, and vetoes. For mutually exclusive event classes $\sum_{di}\mathcal D_{di}\leq1$. Secondary photons and multiple deposits enter through the event reconstruction. The expected counts in time interval $\Delta t_\ell$ are
\begin{equation}
 s_{di\ell}=\int_{\Delta t_\ell}\!\dd t\,w(t)
 \int\dd E\,\dd^3x\,\dd\Omega_n j_\gamma(E,\mathbf x,\mathbf n,t)\mathcal D_{di}(E,\mathbf x,\mathbf n,t),
 \label{eq:supp-counts}
\end{equation}
where $w(t)$ selects the live time. For independent spherical atoms and an isotropic sky, the outgoing directions are uniform. Averaging $\mathcal D_{di}$ over those directions, emission positions, and live time in each run, then summing over selected channels, gives $\varepsilon_r(E)P_{ri}(E)$ in the Letter. The atomic cross section enters separately through $j_\gamma$.

\subsection{Containment and energy reconstruction in liquid xenon}
\label{sec:xe-transport}

Dual-phase liquid-xenon time projection chambers measure prompt scintillation (S1) and delayed electroluminescence (S2) from electronic recoils. For PandaX-4T we use the 20--2800~keV spectra of Ref.~\cite{PandaX2026nuDM}, while the separate low-energy study~\cite{PandaX2025ER} illustrates the energy reconstruction. A deposition $E_{\rm dep}$ produces mean numbers of scintillation photons and electrons satisfying $E_{\rm dep}\simeq W_q(N_\gamma+N_e)$. Calibrating the corrected signals as $Q_{S1}^c=g_1N_\gamma$ and $Q_{S2_b}^c=g_{2_b}N_e$ gives the electron-equivalent energy estimator
\begin{equation}
 E_{ee}=W_q\left(\frac{Q_{S1}^c}{g_1}+\frac{Q_{S2_b}^c}{g_{2_b}}\right),
 \label{eq:PandaX-energy}
\end{equation}
where $W_q=13.7$~eV in Ref.~\cite{PandaX2025ER}. Fluctuations in quanta production, recombination, thresholds, and gain affect the distribution of $E_{ee}$ at fixed deposited energy. The reconstructed position traces the energy deposit and carries no direct information on the incident photon direction.

The same full single-site deposition assumption applies to XENONnT SR0 across 1--30~keV~\cite{XENONnT2022SR0}. In this low-energy X-ray regime, photoabsorption dominates over Compton scattering and the photon attenuation length in liquid xenon is sub-millimeter---far smaller than the dimensions of the fiducial volume---so converted photons deposit their entire energy locally at a single site with negligible boundary escape.

More generally, whenever the absorption length is short compared with the distance to the boundary, the spatial distribution of recoils follows that of the emitting atoms. At MeV energies in PandaX-4T, Compton scattering can spread the deposits over several sites. Summing deposits from a contained photon may recover its full energy, whereas escape shifts events to lower reconstructed energies. A transport simulation validated with calibration data could tabulate the joint distribution of reconstructed energy, position, and site multiplicity for photons produced throughout the xenon. Disjoint single-site and multisite samples could then be fitted with separate backgrounds and a common incident strain. A tighter fiducial cut reduces boundary losses at the expense of active mass.

For independent spherical atoms, integrating Eq.~\eqref{eq:static-atom-kernel} over all outgoing directions removes any dependence on the incident direction. With complete containment and direction-independent selection, even an anisotropic sky therefore produces a constant total rate. The drift field defines a readout axis but does not establish atomic dipole alignment.

\subsection{Photon transport and full-energy-peak efficiency in HPGe LNGS}
\label{sec:germanium}
Unlike large liquid-xenon time projection chambers where keV photons are absorbed locally within the active volume, MeV photons converted in a compact coaxial HPGe crystal and its surrounding shielding have mean free paths comparable to the component thicknesses. Photon escape, Compton scattering, and attenuation between the passive Cu/Pb shields and the active Ge crystal are therefore incorporated directly through the energy-dependent full-energy-peak detection efficiencies $\varepsilon_m(E)$ ($m\in\{\mathrm{Ge},\mathrm{Cu\_Inner},\mathrm{Cu\_Block},\mathrm{Cu\_Shield},\mathrm{Pb}\}$) extracted from the dedicated Geant4 Monte Carlo simulation of the LNGS setup~\cite{donadi2021underground,donadi2021novel}. Summing the five volume-weighted yields $N_m\sigma_m(E)\varepsilon_m(E)$ provides the effective target response used in Sec.~\ref{sec:hpge-scan}.

\subsection{Channel contrasts for an aligned source}
All three underground limits derived above rely on unpolarized, screened atoms. A target with controlled alignment, however, could test the dipole pattern through relative channel rates even without reconstructing each photon's direction. For an axis $\hat{\mathbf u}$, normalizing Eq.~\eqref{eq:isotropic-sky-pattern} to unit angular integral gives
\begin{equation}
 g(\mathbf n)=\frac1{4\pi}\left[1-\frac1{10}P_2(\hat{\mathbf u}\cdot\mathbf n)\right].
 \label{eq:normalized-pattern}
\end{equation}
Here $P_2(v)=(3v^2-1)/2$. For a separable emissivity $j_\gamma=J(E)v(\mathbf x)g(\mathbf n)$, with $\int v\dd^3x=1$ and stable response, define the angularly averaged acceptance and the second moment of accepted directions by
\begin{align}
 A_{di}(E)&=\int\dd^3x\,v\int\frac{\dd\Omega_n}{4\pi}\mathcal D_{di},\nonumber\\
 M_{di,ab}(E)&=\frac1{A_{di}}\int\dd^3x\,v
 \int\frac{\dd\Omega_n}{4\pi}\mathcal D_{di}n_an_b.
\end{align}
For a nonzero acceptance, $\operatorname{Tr}M_{di}=1$. Substituting Eq.~\eqref{eq:normalized-pattern} into Eq.~\eqref{eq:supp-counts} then gives the rate contributed per true energy,
\begin{equation}
 \frac{\dd r_{di}}{\dd E}
 =J(E)A_{di}(E)
 \left[\frac{21}{20}-\frac3{20}u_aM_{di,ab}(E)u_b\right].
 \label{eq:channel-template}
\end{equation}
The narrow-channel limit yields Eq.~\eqref{eq:alignment-asymmetry}. For isotropic acceptance, $M_{di,ab}=\delta_{ab}/3$ and the rate loses all orientation dependence. Between these limits one can fit the channel spectra directly using Eq.~\eqref{eq:channel-template}, including attenuation and energy migration.

\subsection{Sidereal modulation and likelihood}
\label{sec:likelihood}

Rotating a dipole relative to a receiver changes the apparatus response even under an isotropic sky. A sidereal modulation of a fixed apparatus requires both celestial anisotropy and direction-dependent acceptance. To see this, integrate $n_c(\dd\sigma_{\rm mat}/\dd\Omega_n)\mathcal D_{di}$ over source positions and outgoing directions to obtain $\mathcal R_{di}(E,\hat\Omega_{\rm lab})$. Let $\mathsf Q(t)$ rotate celestial coordinates to laboratory coordinates. The instantaneous rate for a stable detector is
\begin{equation}
 r_{di}(t)=\int\dd E\,\frac{c\rhoc\Omega_{\rm GW}(E)}{E^2}
 \int\dd\Omega_{\rm cel}\,\mathcal P_{\rm cel}(E,\Omega_{\rm cel}) \mathcal R_{di}(E,\mathsf Q(t)\hat\Omega_{\rm cel}).
 \label{eq:sidereal-response}
\end{equation}
For an isotropic sky a change of integration variables removes $\mathsf Q(t)$. A direction-independent $\mathcal R_{di}$ also eliminates the time dependence. When the rate varies over a sidereal day $T_\oplus$, its harmonics at $\omega_\oplus=2\pi/T_\oplus$ have coefficients ($m\geq1$)
\begin{align}
 C_{di,m}&=\frac2{T_\oplus}\int_0^{T_\oplus}\!r_{di}(t)\cos(m\omega_\oplus t)\dd t,\nonumber\\
 S_{di,m}&=\frac2{T_\oplus}\int_0^{T_\oplus}\!r_{di}(t)\sin(m\omega_\oplus t)\dd t.
\end{align}
For a nonzero harmonic, $\operatorname{atan2}(S_{di,m},C_{di,m})$ gives its phase relative to the sidereal clock. This phase describes count rates. The measurement averages over the electromagnetic carrier phase. Live-time variations can mimic a modulation and enter through $w(t)$ in Eq.~\eqref{eq:supp-counts}.

For a specified sky and spectrum, write $\Omega_{\rm GW}=A\Omega_{\rm ref}$ with $A\geq0$. Denote the signal at $A=1$ by $s^0_{di\ell}$ and the background by $B_{di\ell}$. Both may depend on nuisance parameters $\eta$. With $\mu_{di\ell}=B_{di\ell}(\eta)+A s^0_{di\ell}(\eta)$, the likelihood for independent Poisson counts is
\begin{equation}
 \mathcal L(A,\eta)=\mathcal L_{\rm aux}(\eta)\prod_{di\ell}
 \frac{\mu_{di\ell}^{N_{di\ell}}e^{-\mu_{di\ell}}}{N_{di\ell}!}.
 \label{eq:likelihood}
\end{equation}
Auxiliary data constrain $\eta$ through $\mathcal L_{\rm aux}$. The Poisson model assumes negligible residual intensity fluctuations on the counting time scale. With known backgrounds, the Fisher information at $A=0$ is $\sum_{di\ell}(s^0_{di\ell})^2/B_{di\ell}$ for positive $B_{di\ell}$. Profiling the backgrounds can reduce this information even when it tightens an observed limit in a particular band (Sec.~\ref{sec:pandax-scan}). The released energy spectra support time-integrated fits only.

\subsection{Conversion rate for a Gaussian charge distribution}
\label{sec:rate-scale}

A simple model illustrates the scale of the microscopic cross section and its sensitivity to screening. The charge factor in Eq.~\eqref{eq:static-atom-kernel} is $Ge^2/(4\pi\epsilon_0c^4)=\alpha\ell_{\rm P}^2=1.91\times10^{-72}~\mathrm m^2$, with $\ell_{\rm P}^2=G\hbar/c^3$.

For a spherical Gaussian distribution of $Z$ electrons with rms radius $a$, the density and its Fourier transform are
\begin{equation*}
 n_e(r)=Z\left(\frac{3}{2\pi a^2}\right)^{3/2}e^{-3r^2/(2a^2)},\qquad
 F_e(Q)=Z e^{-Q^2a^2/6}.
\end{equation*}
We use this analytic form factor only for the benchmark below. Substituting it into Eq.~\eqref{eq:static-atom-kernel}, integrating the outgoing azimuth, and using $Q^2=2k^2(1-\mu)$ gives
\begin{equation}
 \sigma_{\rm toy}(E)=\pi\alpha\ell_{\rm P}^2Z^2
 \int_{-1}^{1}\!\dd\mu\,[1-e^{-b(1-\mu)}]^2 \frac{(1+\mu)(1+\mu^2)}{1-\mu},\qquad b=\frac13\left(\frac{Ea}{\hbar c}\right)^2.
 \label{eq:toy-cross-section}
\end{equation}
Screening removes the forward singularity. For $Z=54$, $a=10^{-10}$~m, and $E=8$~keV, $b=5.48$. The dimensionless integral is 3.878, giving $\sigma_{\rm toy}=6.77\times10^{-68}~\mathrm m^2$.

For independent atoms and unit detection efficiency, Eq.~\eqref{eq:emissivity} gives $\dd N_\gamma/\dd\ln E=TN_{\rm at}c\rhoc\Omega_{\rm GW}\sigma_{\rm toy}/E$. One tonne of xenon contains $4.59\times10^{27}$ atoms. Taking $T$ to be one Julian year and $\rhoc=7.67\times10^{-10}~\mathrm{J\,m^{-3}}$ gives
\begin{equation}
 \left.\frac{\dd N_\gamma}{\dd\ln E}\right|_{8\,\mathrm{keV}}
 =1.76\times10^{-18}\,\Omega_{\rm GW}(8\,\mathrm{keV}).
 \label{eq:toy-counts}
\end{equation}
Even for $\Omega_{\rm GW}=1$ the expected counts in a narrow interval around 8~keV are far below unity. The experimental fits use tabulated atomic form factors.

\subsection{Dependence on the material model}
\label{sec:benchmark-comparison}

\begin{table}[htbp]
\caption{Comparison of idealized cross sections at $a=10^{-10}$~m. Here $\mathcal B=\sigma_{\rm dip}/\sigma_{\rm toy}$. These ratios quantify the dependence on the model. The experimental limits use the screened atomic cross section.}
\label{tab:benchmark-ratios}
\centering
\begin{tabular*}{0.78\linewidth}{@{\extracolsep{\fill}}rrrrr@{}}
\toprule
$E$ (keV) & $ka$ & $I(b)$ & $\mathcal B$ & $\sqrt{\mathcal B}$\\
\midrule
8.0 & 4.05 & 3.878 & 7.53 & 2.74\\
289.5 & 146.7 & 31.157 & 1228 & 35.0\\
1240.7 & 628.8 & 42.798 & 16422 & 128.1\\
\bottomrule
\end{tabular*}
\end{table}

For comparison, averaging Eq.~\eqref{eq:dipole-cross-section} over orientations of an ideal permanent dipole gives $\sigma_{\rm dip}=4G\omega^2p^2/(9\epsilon_0c^6)$. The illustrative choice $p=Zea$ gives
\begin{equation}
 \sigma_{\rm dip}=\frac{16\pi}{9}\alpha\ell_{\rm P}^2Z^2(ka)^2.
 \label{eq:averaged-dipole-cross-section}
\end{equation}
Let $I(b)$ denote the dimensionless integral in Eq.~\eqref{eq:toy-cross-section}. Comparing the two consistently normalized models gives
\begin{equation}
 \frac{\sigma_{\rm dip}}{\sigma_{\rm toy}}
 =\frac{16(ka)^2}{9I[(ka)^2/3]}.
 \label{eq:benchmark-ratio}
\end{equation}
At fixed count endpoint and identical acceptance, the strain limits differ by $\sqrt{\mathcal B}$ (Table~\ref{tab:benchmark-ratios}). The large ratios illustrate the danger of assigning a permanent moment to a neutral atom. At all three energies $ka>1$, so a dipole expansion for a source of size $a$ would fail over part of the angular range. These illustrative ratios cannot rescale the liquid-xenon or HPGe limits.

\subsection{Spectral bins and background-based bounds}
\label{sec:band-limits}

For a specified sky distribution and material response, Eq.~\eqref{eq:supp-counts} can be written as
\begin{equation}
 s_i=\int\dd\ln f\,\mathcal W_i(f)\Omega_{\rm GW}(f),
 \label{eq:band-response}
\end{equation}
where $i$ collects all selected event indices and $\mathcal W_i\geq0$ includes exposure and acceptance. For nonoverlapping frequency bands,
\begin{equation}
 \Omega_{\rm GW}(f)=\sum_a A_a\mathbf1_{\{f\in\mathcal B_a\}},
 \qquad A_a\ge0,
 \label{eq:binned-Omega}
\end{equation}
gives $s_i=\sum_a A_a W_{ia}$ with $W_{ia}=\int_{\mathcal B_a}\mathcal W_i\dd\ln f$. A joint fit can account for migration between bands. A constant $\Omega_{\rm GW}$ within a band corresponds to $h_c\propto f^{-1}$, whereas the Letter tests constant $h_c$ in one band at a time. Section~\ref{sec:shape} allows arbitrary spectral shapes within one band. All these models predict photons produced inside the experiment. A search for photons from neutron-star magnetospheres~\cite{Dandoy2024NeutronStars} requires the corresponding astrophysical conversion and propagation model.

For the Gaussian example, dividing Eq.~\eqref{eq:toy-counts} by $E=8$~keV gives
\begin{equation}
 \frac{\dd N_\gamma}{\dd E}
 =2.20\times10^{-19}\Omega_{\rm GW}\ \mathrm{keV}^{-1}
 \label{eq:toy-counts-per-keV}
\end{equation}
for the same tonne-year exposure. For a narrow interval $\delta=\Delta\ln E\ll1$ about 8~keV, with approximately constant spectrum and response, $s\simeq1.76\times10^{-18}\Omega_{\rm GW}\delta$. Even with zero observed events and zero background, a one-sided 95\% Poisson upper limit is $s_{95}=-\ln(0.05)=2.996$. Consequently,
\begin{equation}
 \Omega_{95}\simeq\frac{1.70\times10^{18}}{\delta}
 \label{eq:toy-zero-background-limit}
\end{equation}
in this illustrative model. A broader interval requires integrating Eq.~\eqref{eq:band-response}. At fixed bandwidth and response per unit mass, the strain reach scales as $(MT)^{-1/2}$ for negligible background. When both signal and background grow with exposure $MT$ and Poisson fluctuations dominate, it scales as $(MT)^{-1/4}$. Background uncertainties can limit further gains. A material comparison therefore requires the accepted yield after screening, transport, and event selection, together with the measured background.

\section{Coherent emission and directional modulation at MHz--THz frequencies}
\label{sec:mhz-array}

\subsection{When do the dipole amplitudes add?}
\label{sec:mhz-form-factor}

Consider $N$ identical neutral cells at $\mathbf x_j$, each with moment $\mathbf p=p\hat{\mathbf u}$. We prescribe the charges in the transverse-traceless coordinates of Sec.~\ref{sec:maxwell}, set the first-order matter current to zero, and use the vacuum field of the complete distribution. For a pair $\pm q$ separated by $\mathbf d$, the exact charge transform about the midpoint is $-2\ii q\sin(\mathbf Q\cdot\mathbf d/2)$. The condition $2kd\ll1$ justifies treating each cell as a dipole even if the full array spans many wavelengths.

Translating the amplitude in Eq.~\eqref{eq:charge-form-amplitude} gives
\begin{align}
 A_N(\mathbf Q)=\frac1N\sum_{j=1}^N e^{-\ii\mathbf Q\cdot\mathbf x_j}, \qquad \mathbf Q=k(\mathbf n-\hat\Omega), \qquad \frac{\dd\sigma_N}{\dd\Omega_n}
 =N^2|A_N(\mathbf Q)|^2\frac{\dd\sigma_1}{\dd\Omega_n},
 \label{eq:mhz-array-factor}
\end{align}
where the single-cell cross section in Eq.~\eqref{eq:dipole-cross-section} refers to the same incident wave. The amplitudes add in phase when $|\mathbf Q\cdot(\mathbf x_j-\mathbf x_l)|\ll1$ for the contributing pairs. At fixed $p$ this gives $N^2$ times the single-cell power, or $N$ times the incoherent sum. At fixed total moment $D=Np$ the compact array radiates like one dipole of moment $D$. Opposite moments can cancel in this limit. For an extended array the phase condition selects directions, since $|\mathbf Q|=2k\sin(\theta/2)$ at scattering angle $\theta$.

For a receiver that sums powers from distinct directions, let $W(\mathbf n,f)$ be the fraction delivered to its output. Then
\begin{align}
 C_W(f;\hat\Omega,H)&=
 \frac{1}{\sigma_1}\int\dd\Omega_n\,W|A_N|^2
 \frac{\dd\sigma_1}{\dd\Omega_n},
 \nonumber\\
 \sigma_{\rm port}^{\rm rad}&=N^2\sigma_1 C_W,\qquad
 P_{\rm port}^{\rm rad}=F_g\sigma_{\rm port}^{\rm rad}.
 \label{eq:mhz-C}
\end{align}
Here $0\le C_W\le1$ and $W=1$ gives the total radiation. A coherent receiver must first project the complex field onto its mode and then square the result. We take the radiation-zone limit of Eq.~\eqref{eq:E-far}. For an array of radius $a$ at distance $R$ this requires $R\gg a$, $kR\gg1$, and negligible phase curvature, $ka^2/R\ll1$.

\subsection{Frequency dependence for a transverse plane wave}
\label{sec:mhz-frequency}

As an idealized benchmark, consider a uniform continuum distribution of aligned moments inside a sphere of radius $a$. The volume average of $e^{-\ii\mathbf Q\cdot\mathbf x}$ is
\begin{equation}
 F(x)=\frac{3(\sin x-x\cos x)}{x^3},\qquad x=a|\mathbf Q|,\quad F(0)=1.
 \label{eq:mhz-sphere}
\end{equation}
For independent, uniformly sampled cell positions the diagonal and off-diagonal terms in the squared sum give $\langle |A_N|^2\rangle=1/N+(1-1/N)|F|^2$. We use the continuum limit $|F|^2$. A sparse, periodically poled, or layered array with spacing $d\sim\lambda$ can instead sustain constructive interference through the array structure factor $|\sum_{j=1}^N e^{-\ii\mathbf Q\cdot\mathbf x_j}|^2$ where the uniform-sphere factor $F$ is small, enabling coherent macroscopic volumes in the sub-THz to THz window ($\sim30~\mathrm{GHz}\text{--}10~\mathrm{THz}$, $E\sim10^{-4}\text{--}4\times10^{-2}$~eV).

For incidence perpendicular to $\hat{\mathbf u}$, azimuthal integration of Eq.~\eqref{eq:dipole-cross-section} with $W=1$ gives
\begin{equation}
 C_\perp(ka)=\frac{15}{56}\int_{-1}^1\dd\mu\, (1+\mu)^2(1+\mu^2)\left|F\big(ka\sqrt{2(1-\mu)}\big)\right|^2,
 \qquad \mu=\mathbf n\cdot\hat\Omega.
 \label{eq:mhz-sphere-C}
\end{equation}
This fraction is independent of polarization. When $ka\ll1$, $C_\perp\to1$ and the total cross section scales as $f^2$. For $ka\gg1$ the forward lobe narrows to an angle of order $1/(ka)$. Changing variables to $x=ka\sqrt{2(1-\mu)}$ gives $|\dd\mu|=x\,\dd x/(ka)^2$. The angular weight tends to a constant at $\mu=1$ and $\int_0^\infty x|F(x)|^2\dd x$ converges. Thus $C_\perp\propto(ka)^{-2}$ and $\sigma_N$ approaches a constant as long as the continuum and point-dipole approximations hold. At fixed peak strain $h_0^2=|h_+|^2+|h_\times|^2$, the incident flux adds a factor $f^2$. The radiated power therefore grows as $f^4$ in the compact limit and as $f^2$ at high frequency. A receiver that excludes the forward lobe can lose this gain.

\begin{table}[htbp]
 \caption{Idealized benchmark for a plane wave incident perpendicular to the dipoles in a uniform sphere of radius $a=10$~m and total moment $D=1$~C\,m in vacuum. The last column is total radiated power per squared peak strain. Both power and cross section scale as $D^2$ at fixed geometry. No receiving apparatus is assumed.}
 \label{tab:mhz-ideal}
 \centering
 \begin{tabular*}{0.78\linewidth}{@{\extracolsep{\fill}}rrrr@{}}
 \toprule
 $f$ (MHz) & $C_\perp$ & $\sigma_N$ (m$^2$) & $P_{\rm rad}/h_0^2$ (W)\\
 \midrule
 $1$ & $0.993$ & $1.90\times10^{-37}$ & $3.01\times10^{10}$\\
 $10$ & $0.541$ & $1.03\times10^{-35}$ & $1.64\times10^{14}$\\
 $100$ & $0.0108$ & $2.07\times10^{-35}$ & $3.27\times10^{16}$\\
 \bottomrule
 \end{tabular*}
\end{table}

For the $a=10$~m benchmark sphere in Table~\ref{tab:mhz-ideal}, $ka=1$ lies at $4.77$~MHz, marking the change in scaling. Because $C_\perp$, $C_\parallel$, and $C_{\rm iso}$ depend solely on the dimensionless product $ka=\omega a/c$, these coherence fractions remain invariant when rescaling $a$ at fixed $ka$ (for example, $a=1$~cm shifts $ka=1$ to $4.77$~GHz), while the absolute radiated power scales with $a$ and $D^2$. The optimum frequency of a detector also depends on collection and noise. The illustrative moment $D=1$~C\,m requires considerable stored energy. Integrating the exterior dipole energy density and using orthogonality of the other multipoles gives, for any neutral source confined within $a$ in vacuum,
\begin{equation}
 U_{\rm ext}\geq\frac{D^2}{12\pi\epsilon_0a^3}.
 \label{eq:mhz-field-energy}
\end{equation}
The lower bound is $3.0\times10^6$~J for this example. At fixed size and field energy, increasing $N$ alone cannot produce unlimited gain. With shielding, the induced charges must also enter the source.

\subsection{Rotating the dipoles under an isotropic sky}
\label{sec:array-rotation}

Table~\ref{tab:mhz-ideal} integrates over outgoing directions for one incident wave. To predict the power in a fixed outgoing direction $\mathbf n$ under an isotropic sky, we instead integrate over incident waves. Multiplying the integrand of $\mathcal J_{ij}$ in Sec.~\ref{sec:stochastic} by $|F(x)|^2$ leaves the same transverse weight as in Eq.~\eqref{eq:mhz-sphere-C}. The longitudinal projection gives
\begin{equation}
 C_\parallel(ka)=\frac{5}{8}\int_{-1}^1\dd\mu\,(1-\mu^4)|F(x)|^2,
 \qquad x=ka\sqrt{2(1-\mu)}.
 \label{eq:mhz-longitudinal}
\end{equation}
With $W_\perp=7C_\perp$, $W_\parallel=6C_\parallel$, and $\cos\vartheta=\hat{\mathbf u}\cdot\mathbf n$, the finite-array generalization of Eq.~\eqref{eq:isotropic-sky-pattern} is
\begin{equation}
 \frac{\dd^2\langle P_N\rangle}{\dd f\,\dd\Omega_n}
 =\frac{\omega^4D^2S_h(f)}{960\pi^2\epsilon_0c^3}
 \left(W_\perp\sin^2\vartheta+W_\parallel\cos^2\vartheta\right).
 \label{eq:array-angular-power}
\end{equation}
Integrating over $\mathbf n$ gives the total power relative to a compact dipole of the same moment at the same frequency, $C_{\rm iso}=(2W_\perp+W_\parallel)/20$. Rotation leaves this integral unchanged.

Consider two equally sensitive narrow channels along fixed $\hat{\mathbf x}$ and $\hat{\mathbf y}$ axes. At each static setting $\hat{\mathbf u}=(\cos\phi,\sin\phi,0)$, their signal powers in the same narrow band obey
\begin{equation}
 \frac{P_x-P_y}{P_x+P_y}=-m\cos(2\phi),\qquad
 m=\frac{W_\perp-W_\parallel}{W_\perp+W_\parallel}.
 \label{eq:array-contrast}
\end{equation}
In the compact limit $m=1/13$, as in Eq.~\eqref{eq:alignment-asymmetry} (giving $(P_x-P_y)/(P_x+P_y)=+1/13$ when the dipole axis lies along $\hat{\mathbf y}$, i.e., $\phi=\pi/2$). A circular channel of uniform acceptance and half-angle $\beta$ averages the quadrupole by a factor $b_2=\cos\beta(1+\cos\beta)/2$. For two such channels the compact-limit contrast becomes $3b_2/(40-b_2)$, or $6.19\%$ at $\beta=30^\circ$.

Figure~\ref{fig:dipole} of the Letter shows why a larger fractional modulation can accompany a smaller power fraction. As the forward lobe narrows, the longitudinal weight $1-\mu^4$ vanishes on axis while the transverse weight remains finite. At 10~MHz the benchmark sphere retains $44.1\%$ of the compact source's power and the narrow-channel contrast reaches $50.3\%$. Because both $C_{\rm iso}$ and $m$ are functions of $ka$ alone, the curves in Fig.~\ref{fig:dipole} of the Letter apply directly to rescaled uniform spheres across the MHz--GHz band. Comparing the channel differences at $\phi$ and $\phi+90^\circ$ cancels stable additive offsets. A $180^\circ$ reversal provides a null test. Changes in pickup or bias that track the orientation require independent calibration.

\subsection{From radiated power to receiver noise}
\label{sec:mhz-noise}

At 1 and 10~MHz the scales $1/k$ are 47.7 and 4.77~m, respectively. A nearby pickup can sample the quasistatic field of a cell, of order $h_0p/(4\pi\epsilon_0 R^3)$ in the coordinates of Sec.~\ref{sec:retarded}. The vacuum solution follows by translating Eqs.~\eqref{eq:E-exact} and \eqref{eq:B-exact} to each cell and including the incident phase $e^{\ii k\hat\Omega\cdot\mathbf x_j}$. A terminal voltage also depends on electrode motion, induced currents, boundaries, and the observer's frame. Because sound travels much more slowly than light, an electromagnetically compact apparatus can support elastic resonances~\cite{Ratzinger:2024,Gue2026Overlap}. Converting the local field to power using the plane-wave impedance would miss these effects.

For a coherent tone of known frequency, phase, direction, and polarization, let $\mathcal R_y=y_{\rm pk}/h_0$ be the steady-state response of a linear observable $y$. With one-sided noise spectrum $S_y$ locally flat across the matched-filter bandwidth, the equivalent input strain noise and minimum peak strain at signal-to-noise ratio $\rho_*$ over time $\tau$ are
\begin{equation}
 S_h^{\rm inst}=\frac{S_y}{|\mathcal R_y|^2},\qquad
 h_{0,\min}=\rho_*\sqrt{\frac{S_h^{\rm inst}}{\tau}}.
 \label{eq:mhz-input-noise}
\end{equation}
For a matched load $R_L$, define $\mathcal K=P_{\rm port}/h_0^2$ and let $\mathcal N$ be the available noise power per hertz. The peak voltage satisfies $V_{\rm pk}^2=2R_L P_{\rm port}$ and the one-sided voltage noise is $R_L\mathcal N$. Hence $S_h^{\rm inst}=\mathcal N/(2\mathcal K)$.

At 10~MHz, $\hP f/k_B=4.80\times10^{-4}$~K, so the classical approximation $\mathcal N=k_BT_{\rm sys}$ applies at $T_{\rm sys}=4$~K. In the plane-wave example of Table~\ref{tab:mhz-ideal}, $h_0=10^{-21}$ gives $1.64\times10^{-28}$~W in total. If a matched receiver collected a fraction $\eta_{\rm rad}$ of this radiation, its equivalent amplitude noise at 4~K would be $4.10\times10^{-19}\eta_{\rm rad}^{-1/2}~\mathrm{Hz}^{-1/2}$. This illustrates the dependence on collection efficiency. Predicting a strain sensitivity requires the measured transfer and noise, and a stochastic search also requires the averaging described in Sec.~\ref{sec:cavity-comparison}.

\section{Comparison with resonant electromagnetic detectors}
\label{sec:cavity-comparison}

\subsection{Direct conversion and pumped cavities}

The frequency seen by a receiver depends on how the electromagnetic field is maintained. In a static magnetic field, a GW drives a microwave cavity at the GW frequency $\omega_g$~\cite{Berlin2022Microwave}. Resonant enhancement requires both a mode near $\omega_g$ and a nonzero overlap with the induced source. The same conditions apply to a resonant pickup for the array in Sec.~\ref{sec:mhz-array}. Proposed resonators extend direct conversion to frequencies of several hundred MHz~\cite{ReinaValero2025RADES}. A reanalysis of CAPP-12T data obtained a 90\% limit of $h_0\simeq3.9\times10^{-21}$ for a monochromatic source in the most favorable direction within a 2~MHz scan centered at 5.311~GHz~\cite{Kim2026CAPP}. Here 2~MHz is the scan width.

In a pumped superconducting radio-frequency (SRF) cavity, a GW couples a populated mode at $\omega_p$ to a signal mode at $\omega_s$. The upper sideband is resonant when $\omega_g\simeq\omega_s-\omega_p$. A pair of GHz modes can therefore probe a much smaller GW frequency. In MAGO-type designs the GW drives the walls, changing the mode coupling. The direct metric coupling to the pump also contributes. The two amplitudes must be evaluated in the same frame and added coherently~\cite{Berlin2023MechanicalBars,Fischer2025MAGO,Gue2026Overlap}.

Normalize each mode amplitude by its cycle-averaged energy $|a_i|^2=U_i$. Let $g_h$ be the complex upper-sideband coupling per unit peak strain, including the sideband factor for a real wave of specified direction and polarization. With a steady, undepleted pump, the signal amplitude and power gain are
\begin{align}
 a_s &=\frac{\ii g_h h_0 a_p}{\kappa_s/2-\ii\Delta},\nonumber\\
 \mathcal K_{\rm cav}
 &=\frac{P_{\rm port}}{h_0^2}
 =\frac{\kappa_{\rm ext}U_p|g_h|^2}
 {\Delta^2+(\kappa_s/2)^2},
 \label{eq:mhz-cavity-response}\\
 \mathcal K_{\rm cav}(0)
 &=4\eta_{\rm ext}U_p|g_h|^2\frac{Q_L}{\omega_s}.
 \label{eq:mhz-cavity-resonance}
\end{align}
Here $\Delta=\omega_p+\omega_g-\omega_s$, $\kappa_s=\kappa_{\rm int}+\kappa_{\rm ext}=\omega_s/Q_L$ is the total signal-mode energy decay rate, and $\eta_{\rm ext}=\kappa_{\rm ext}/\kappa_s$ is the fraction extracted at the observed port. The loaded quality factor $Q_L$ sets the power linewidth $f_s/Q_L$ for slowly varying coupling. The amplitude builds up over $2/\kappa_s$, so shorter signals require the time-dependent response.

In the long-wavelength limit, a mechanical mode of angular frequency $\omega_m$ and quality factor $Q_m$ contributes a factor
\begin{equation}
 \frac{\omega_g^2}{\omega_m^2-\omega_g^2-\ii\omega_g\omega_m/Q_m}
 \label{eq:mhz-cavity-mechanics}
\end{equation}
to the wall coupling, weighted by its overlap with the tidal drive and with the electromagnetic modes. Both mechanical and electromagnetic resonances can therefore shape the response across the band.

\subsection{Comparing signals at the receiver}

For the same incident wave, Eq.~\eqref{eq:mhz-input-noise} allows a comparison at matched receiver ports. Write $\mathcal N$ for the available input noise power per hertz at the same reference plane as the signal power. The pumped cavity has the lower equivalent strain noise for a steady coherent tone if
\begin{equation}
 \frac{\mathcal K_{\rm cav}}{\mathcal N_{\rm cav}}
 >
 \frac{\eta_{\rm rad}P_{\rm rad}/h_0^2}{\mathcal N_{\rm arr}},
 \label{eq:mhz-sensitivity-compare}
\end{equation}
where $\eta_{\rm rad}$ is the collected fraction of the array's radiated power. For a local pickup, replace $\eta_{\rm rad}P_{\rm rad}/h_0^2$ by its calibrated gain. The pump supplies energy to the sideband, so $P_{\rm port}/F_g$ for this device measures power transfer and cannot be interpreted as an elastic conversion cross section.

For example, assume equal input noise, complete collection of the radiation in the 10~MHz row of Table~\ref{tab:mhz-ideal}, and an on-resonance cavity with $f_s=2$~GHz, $Q_L=10^9$, $U_p=1$~J, and $\eta_{\rm ext}=1/2$. Matching the two gains requires $|g_h|\simeq3.2\times10^7~\mathrm{s^{-1}}$ per unit strain. The corresponding signal-mode linewidth is 2~Hz and the amplitude buildup time is 0.16~s. This example specifies a required coupling for an assumed receiver.

The MAGO prototype provides a separate experimental reference. Room-temperature tests characterized the mechanical and electromagnetic modes of the two-cell niobium cavity~\cite{Fischer2025MAGO}. At 2~K, the measured splitting near 2~GHz was about 11~kHz, the intrinsic symmetric-mode quality factor was about $10^{10}$, and the mounted mechanical modes had quality factors of order $10^3$~\cite{Dokuyucu2026MAGO}. The loaded signal-mode $Q_L$ in Eq.~\eqref{eq:mhz-cavity-resonance} also includes extraction losses. A MHz search would require a suitable splitting, calibrated mode overlaps, and a noise budget including mechanical motion, pump leakage, oscillator fluctuations, and receiver noise~\cite{Berlin2023MechanicalBars,Dokuyucu2026MAGO}.

\paragraph{Stochastic signals.}
For an isotropic unpolarized background, let $\mathcal K_A$ denote the power gain per squared peak strain for a single polarization and direction. In the one-sided convention of Eq.~\eqref{eq:strain-psd}, the mean signal power per unit frequency at the port is
\begin{equation*}
 \frac{\dd\langle P_{\rm port}\rangle}{\dd f}
 =2\overline{\mathcal K}(f) S_h(f),
 \qquad \overline{\mathcal K}=\frac{1}{8\pi}\sum_A\int\dd\hat\Omega\,\mathcal K_A .
\end{equation*}
The factor of two converts squared peak amplitude to a response per unit strain variance. Inferring $h_c$ then requires a signal bandwidth and a way to distinguish signal and noise, such as cross-correlation of calibrated detectors with known overlap and independently characterized noise. This prevents a direct comparison of a coherent-tone threshold with the stochastic bounds in Secs.~\ref{sec:pandax-scan}--\ref{sec:hpge-scan}.

\section{Frequency range and cosmological interpretation}
\label{sec:cosmology}

\subsection{From strain to spectral energy density}
\label{sec:energy-translations}
In the convention of Eqs.~\eqref{eq:Omega-Sh}--\eqref{eq:hc-normalization}, with $H_0=100\,h_{100}~\mathrm{km\,s^{-1}\,Mpc^{-1}}$ and $h_{100}=0.674$ ($H_0=2.184\times10^{-18}~\mathrm{s^{-1}}$, $2\pi^2/(3H_0^2)=1.379\times10^{36}~\mathrm{s^2}$), the characteristic strain $h_c(f)$ translates into the fractional GW energy density per logarithmic frequency interval $\Omega_{\rm GW}(f)=\rhoc^{-1}\,\dd\rho_{\rm GW}/\dd\ln f$ via
\begin{equation}
 \Omega_{\rm GW}(f)
 =\frac{2\pi^2}{3H_0^2}f^2 h_c^2(f).
 \label{eq:pandax-omega}
\end{equation}
Across a band $B$ of width $\Delta E$ centered at $E_j=\hP f_j$ with logarithmic width $L_B=\ln[(E_j+\Delta E/2)/(E_j-\Delta E/2)]$ and constant $h_c=h_j$, the band-integrated energy density scales with $h_B^2=h_j^2 L_B$ as
\begin{equation}
 \int_B \Omega_{\rm GW}(f)\,\dd\ln f
 =\frac{2\pi^2 f_j^2}{3H_0^2}\,h_B^2\,\frac{\Delta E}{E_j L_B}.
 \label{eq:omega-band}
\end{equation}
Because of the $f^2$ prefactor, even strain bounds of order $10^{-28}\text{--}10^{-26}$ at keV--MeV photon energies correspond to large values of $\Omega_{\rm GW}$:
\begin{itemize}
 \item \emph{XENONnT SR0} ($22.5$~keV, $f_j=5.440\times10^{18}$~Hz, $\Delta E=1$~keV): $h_{c,90}=2.86\times10^{-27}$ gives $\Omega_{\rm GW,90}=3.34\times10^{20}$, and $h_{B,90}=6.04\times10^{-28}$ gives $\int_B\Omega_{\rm GW}\,\dd\ln f<1.49\times10^{19}$.
 \item \emph{PandaX-4T} ($290$~keV, $f_j=7.012\times10^{19}$~Hz, $\Delta E=4$~keV): $h_{c,90}=3.36\times10^{-27}$ gives $\Omega_{\rm GW,90}=7.65\times10^{22}$, and $h_{B,90}=3.945\times10^{-28}$ gives $\int_B\Omega_{\rm GW}\,\dd\ln f<1.06\times10^{21}$. At its strain minimum ($2486$~keV, $f_j=6.011\times10^{20}$~Hz), $h_{c,90}=6.27\times10^{-28}$ gives $\Omega_{\rm GW,90}=1.96\times10^{23}$, and $h_{B,90}=2.51\times10^{-29}$ gives $\int_B\Omega_{\rm GW}\,\dd\ln f<3.14\times10^{20}$.
 \item \emph{HPGe LNGS} ($1670$~keV, $f_j=4.038\times10^{20}$~Hz, $\Delta E=20$~keV): $h_{c,90}=1.11\times10^{-26}$ gives $\Omega_{\rm GW,90}=2.77\times10^{25}$, and $h_{B,90}=1.21\times10^{-27}$ gives $\int_B\Omega_{\rm GW}\,\dd\ln f<3.32\times10^{23}$. At the high-energy endpoint ($3790$~keV, $f_j=9.164\times10^{20}$~Hz), $h_{c,90}=1.73\times10^{-26}$ gives $\Omega_{\rm GW,90}=3.47\times10^{26}$, and $h_{B,90}=1.26\times10^{-27}$ gives $\int_B\Omega_{\rm GW}\,\dd\ln f<1.83\times10^{24}$.
\end{itemize}

\subsection{Frequency overlap with other conversion searches}
\label{sec:comparison-searches}
Combining XENONnT SR0, PandaX-4T, and the LNGS HPGe detector provides continuous, intrinsically isotropic ($4\pi$) coverage across $3.63\times10^{17}\text{--}9.16\times10^{20}$~Hz ($1\text{--}3800$~keV). Direct laboratory bounds in this band are otherwise sparse: magnetic-conversion searches with the CAST helioscope~\cite{Ejlli2019ConversionLimits} probe only a narrow X-ray window around $(5\text{--}12)\times10^{18}$~Hz ($\sim21\text{--}50$~keV) with strongly directional acceptance, relaxing to $h_c\sim8\times10^{-26}$ for an isotropic stochastic background~\cite{Liu2024Planetary,Aggarwal2025Above10kHz}. Both liquid-xenon searches improve upon this isotropic sensitivity by more than an order of magnitude across the overlapping X-ray band while extending coverage down to $1$~keV (XENONnT SR0) and up to $2.8$~MeV (PandaX-4T), and HPGe independently constrains $1.0\text{--}2.8$~MeV in a solid-state target before extending the upper reach uniquely to $3.8$~MeV ($9.16\times10^{20}$~Hz). At much lower frequencies (MHz--THz), coherent aligned dipole arrays (Sec.~\ref{sec:mhz-array}) complement narrowband magnetized cavities, pumped superconducting resonators, and mechanical bars~\cite{Berlin2022Microwave,ReinaValero2025RADES,Kim2026CAPP,Berlin2023MechanicalBars,Fischer2025MAGO,Dokuyucu2026MAGO} and offer a path into the largely unexplored sub-THz to THz window.

\subsection{Cosmological scale and source interpretation}
\label{sec:cosmological-scale}
For a stationary, isotropic background present prior to big-bang nucleosynthesis and recombination, cosmological limits on additional relativistic degrees of freedom ($\Delta N_{\rm eff}$) restrict the total integrated GW energy density to~\cite{Caprini:2015zlo,Aggarwal2021UHF,Aggarwal2025Above10kHz}
\begin{equation}
 \int \Omega_{\rm GW}(f)h_{100}^2\,\dd\ln f \lesssim 10^{-6}.
 \label{eq:integrated-radiation-bound}
\end{equation}
Comparing Eqs.~\eqref{eq:omega-band} and \eqref{eq:integrated-radiation-bound} shows that current underground atomic-conversion bounds sit many orders of magnitude above the cosmological radiation limit, reflecting the $f^2$ scaling in Eq.~\eqref{eq:pandax-omega}. Consequently, these bounds do not yet constrain primordial backgrounds such as thermal or reheating plasmas~\cite{nakayama2019stochastic,Ringwald2021Thermometer}; rather, they represent direct, model-independent laboratory constraints on late-Universe, local, or transient high-frequency GW fluxes (for example, from nearby exotic compact objects or evaporating sub-solar primordial black holes~\cite{Anantua2009PBH,Ireland2023PBH,Aggarwal2025Above10kHz}) that evade early-Universe $\Delta N_{\rm eff}$ bounds.

\section*{Data and code availability}
\begingroup
\raggedright
The electronic-recoil spectra and nominal background models used in our analysis of PandaX-4T~\cite{PandaX2026nuDM} and XENONnT SR0~\cite{XENONnT2022SR0} are publicly available. The LNGS HPGe spectrum~\cite{donadi2021underground,donadi2021novel} and the corresponding Monte Carlo simulation results are available from the authors upon reasonable request. Although the Geant4 simulation framework is freely available, certain details of the experimental geometry implemented in the simulations are subject to a nondisclosure agreement with the manufacturer.

\endgroup

OpenAI Codex assisted in writing and testing the numerical analysis and plotting scripts and in editing the text.

\end{document}